\documentclass[preprint, 11pt]{elsarticle}
\usepackage{setspace}
\usepackage[english]{babel}
\usepackage[T1]{fontenc}
\usepackage[utf8]{inputenc}
\usepackage{amssymb}
\usepackage{amsthm}
\usepackage{amsmath,stix}
\usepackage{soul}
\usepackage{lipsum}
\usepackage[normalem]{ulem}
\usepackage{adjustbox}

\usepackage{upgreek} 
\usepackage{chemmacros} 

\usepackage{graphicx}
\usepackage{caption}
\usepackage{subcaption}
\usepackage{comment}
\usepackage{hyperref}
\usepackage{tikz}
\usepackage[margin=1in]{geometry}
\usetikzlibrary{backgrounds, shapes, shadows, positioning}

\usetikzlibrary{shapes, shadows, positioning}
\tikzset{dexteritas/.cd,
shifted path label/.style={pos=0.5,draw=none,rectangle,auto,sloped}}
\tikzset{shifted path/.style args={from #1 to #2 by #3}{insert path={
let \p1=($(#1.east)-(#1.center)$),
\p2=($(#2.east)-(#2.center)$),\p3=($(#1.center)-(#2.center)$),
\n1={veclen(\x1,\y1)},\n2={veclen(\x2,\y2)},\n3={atan2(\y3,\x3)} in
(#1.{\n3+180+asin(#3/\n1)}) to 
(#2.{\n3-asin(#3/\n2)})
}}}
\tikzset{labeled shifted path/.style args={from #1 to #2 by #3 label #4}{insert path={
let \p1=($(#1.east)-(#1.center)$),
\p2=($(#2.east)-(#2.center)$),\p3=($(#1.center)-(#2.center)$),
\n1={veclen(\x1,\y1)},\n2={veclen(\x2,\y2)},\n3={atan2(\y3,\x3)} in
(#1.{\n3+180+asin(#3/\n1)}) to node[dexteritas/shifted path label]{#4}
(#2.{\n3-asin(#3/\n2)})
}}}

\usepackage{xcolor,colortbl}
\usepackage{color}

\newtheorem{proposition}{Proposition}
\newtheorem{theorem}{Theorem}
\newdefinition{example}{Example}

\newdefinition{definition}{Definition}

\newcommand{\cP}{{\cal P}}
\newcommand{\cL}{{\cal L}}
\newcommand{\cLM}{{\cal L}^M}
\newcommand{\cW}{{\cal W}}
\newcommand{\cWm}{{\cal W}^m}
\newcommand{\x}{\bar{x}}
\newcommand{\cU}{{\cal U}}
\newcommand{\cB}{{\cal B}}

\newcommand{\cS}{{\cal S}}
\newcommand{\cD}{{\cal D}}

\newcommand{\cNT}{n{\cal T}}
\newcommand{\cDT}{d{\cal T}}
\newcommand{\cPNT}{{\cal P}n{\cal T}}
\newcommand{\cPDT}{{\cal P}d{\cal T}}
\newcommand{\nT}{n{\cal T}}

\newcommand{\remove}[1]{}

\newcommand{\tblue}[1]{\textcolor{blue}{#1}}
\newcommand{\tgreen}[1]{\textcolor{green}{#1}}
\newcommand{\tred}[1]{\textcolor{red}{#1}}

\newcommand{\REMOVEALL}[1]{}

\journal{}

\begin{document}

\begin{frontmatter}

\title{Graph-based simple games for social imbalance analysis}

\author[inst1]{Xavier Molinero}
\ead{xavier.molinero@upc.edu}
\affiliation[inst1]{organization={Mathematics Department, Universitat Politècnica de Catalunya - BarcelonaTech (UPC)},
addressline={Colom, 11, Terrassa}, 
postcode={E-08222},
country={Spain}}

\author[inst2,inst3]{Fabi\'an Riquelme\texorpdfstring{\corref{cor1}}{*}}
\ead{fabian.riquelme@upc.edu}

\author[inst2,inst4]{Maria Serna}
\ead{maria.serna@upc.edu}

\affiliation[inst2]{organization={Computer Science Department, Universitat Politècnica de Catalunya - BarcelonaTech (UPC)},
addressline={Jordi Girona Salgado 1-3, Barcelona},
postcode={E-08034}, 
country={Spain}}

\affiliation[inst3]{organization={Escuela de Ingenier\'ia Inform\'atica, Universidad de Valpara\'iso},
addressline={General Cruz 222},
city={Valparaíso},
country={Chile}}
\cortext[cor1]{Corresponding author}

\affiliation[inst4]{organization={Institute of Mathematics (IMTech), Universitat Politècnica de Catalunya - BarcelonaTech (UPC)},
addressline={Jordi Girona Salgado 1-3, Barcelona},
postcode={E-08034}, 
country={Spain}}

\begin{abstract}
Signed networks are widely used to model polarized social relations, where positive edges represent friendship and negative edges animosity.
A key concept in studying social conflict is structural balance: a signed network is balanced if and only if it contains no negative cycles, allowing a partition of vertices into two clusters with only positive edges within clusters and only negative edges between them.
More generally, a network is socially stable if and only if it has no disruptor cycles (i.e., cycles with exactly one negative edge), which allows two or more balanced clusters. In this paper, we introduce eight simple game models on signed networks to study structural imbalance.
The key structures are negative and disruptor cycles, particularly triangles as minimal conflict patterns.
We provide characterizations and computational complexity results for several properties, parameters, and power indices. Our results show that, while some problems are polynomial-time solvable for all games, others remain computationally hard.
These results extend directly to the corresponding dual properties on the dual game.
\end{abstract}


\end{frontmatter}

\section{Introduction}

Signed social networks are graph-based models used to represent real-life conflict situations~\cite{Tang2016}. Vertices represent actors, and edges their relationships, which are dichotomous: positive (friendship, alliance, agreement) or negative (animosity, rivalry, disagreement)~\cite{TaLu16}. These networks are widely studied for applications such as influence diffusion~\cite{Singh2025} and community detection~\cite{Abdulrahman2023}, but have traditionally been used to analyze structural balance~\cite{WF94}, with applications in psychology~\cite{Rawlings2017}, neuroscience~\cite{Saberi2026}, and geopolitics~\cite{Estrada2019}, just to mention a few.

A network is \textit{(structurally) balanced} if it contains no negative cycles~\cite{Cartwright1956}, which allows partitioning actors into two clusters with only positive edges within clusters and only negative edges between them~\cite{Hei46}. This notion can be relaxed via \textit{social stability}: a network is socially stable if it has no disruptor cycles (i.e., cycles with exactly one negative edge), allowing a partition into more than two balanced clusters~\cite{WF94}.

In practice, most real networks are neither balanced nor socially stable. This has motivated measures of structural imbalance to quantify conflict~\cite{Estrada2014,Talaga2023}. A prominent example is the \textit{frustration index}, defined as the minimum number of edges whose removal (or sign reversal) yields a balanced network~\cite{Harary1959}. However, computing this index is NP-hard~\cite{Aref2019}, motivating the development of alternative computational tools.

One approach is to define cooperative game models on signed networks, thereby enabling the use of tools from cooperative game theory. A \textit{cooperative game} consists of a set of players (i.e., the actors) and a characteristic function assigning a value or payoff to each \textit{coalition} (subset of players).
When coalition values are binary, coalitions are classified as either \textit{winning} (value 1) or \textit{losing} (value 0).
In particular, a \textit{simple game} is a cooperative game with a binary, monotonic characteristic function, so every superset of a winning coalition is also winning.
For this article, simple games are particularly suitable, as we aim to determine whether coalitions exhibit imbalance or not.

Many graph-based cooperative games exist~\cite{CEW12,MRS15,Molinero2019}, including some simple games. Notably, \textit{path disruption games}~\cite{BP10} are defined on a graph with distinguished vertices $s$ (source) and $t$ (target), where a coalition is winning if every $s$–$t$ path intersects it. Models on signed networks are even scarcer. Existing models rely on connectivity~\cite{Basallote2024}, positive connectivity~\cite{Skibiski2022}, or weighted signed graphs~\cite{Mou2026}, while simple game models on signed graphs are largely unexplored. In this context, in~\cite{MRS2024} are introduced \textit{social disruption games}, where a coalition is winning if its induced subgraph contains a disruptor cycle. Thus, the key structures are cycles preventing clustering and thus generating conflict situations. For these games, the computational complexity of problems concerning players, coalitions, and the game as a whole was analyzed.

In this article, we introduce several simple games designed to analyze different levels of structural imbalance from the point of view of the nodes or of groups of nodes. Following the definition of disruption games, we introduce \textit{unbalance games}, in which a coalition wins when it contains a negative cycle, so when the graph restricted to that coalition is unbalanced. Negative cycles—and particularly small ones—are crucial obstacles to the complete network clusterability~\cite{Estrada2019}. Taking this into consideration, we introduce \textit{negative triangle games} and \textit{disruption triangle games}, where winning coalitions contain negative and disruptor triangles, respectively. Thus modeling the obstructions related to weaker levels of conflict.  The frustration index considers a different vision  as there the objective is to remove edges to avoid imbalance. From this idea but  applied to vertices, we introduce  another set of simple games.  We define \textit{balance games}, where a coalition wins if its removal leaves a balanced network, i.e.,
the remaining graph does not contain negative cycles, thus the coalition prevents stability.
We extend this prevention notion to other clusterability obstacles by introducing \emph{social stable games}, \textit{negative triangle preventing games} and \textit{disruption triangle preventing games}, where the removal of winning coalitions leaves a network free of negative cycles, negative triangles or disruptor triangles, respectively.
In our game theoretical framework, the two games defined for each of the considered combinatorial obstacles to conflict are dual to each other. We exploit this duality in our complexity analysis.

Modeling social imbalance through simple games provides a unified framework that combines parameters and properties from game theory and signed graph theory.
We consider several structural parameters, player properties, and power indices (see~\cite{TZ99}, for detailed motivation).
The parameters \textit{length} and \textit{width} 
measure the smallest imbalanced subgraph and the largest balanced subgraph, respectively.
We also study player properties such as being \textit{dummy}, \textit{passer}, \textit{vetoer},
\textit{dictator},
\textit{critical} or \textit{symmetric}.
In the same vein,
\textit{properness}, \textit{strongness}, and \textit{decisiveness} translate here to whether a signed graph can be partitioned into two signed induced subgraphs that are both imbalanced or/and both balanced.
Moreover, the \textit{Shapley–Shubik} (SSval) and \textit{Banzhaf} (Bval) values quantify individual influence over imbalance creation.

Finally, we complement this structural study with a computational analysis of the non-trivial properties. Table~\ref{tab:results-2} summarizes our results, establishing the computational complexity of most of the problems considered. As expected, problem complexity scales with the number of imbalance structures permitted in our game definition.

\begin{table}[t]
\caption{Summary results and open questions.
As usual, complexity classes ending with H mean ``-hard'' and with C mean ``-complete''.\label{tab:results-2}}
\begin{adjustbox}{max width=\textwidth}
\begin{tabular}{|@{\,}c|@{\,}@{\,}c@{\,}@{\,}c@{\,}@{\,}c@{\,}@{\,}c@{\,}|@{\,}c@{\,}@{\,}c@{\,}c@{\,}c|}\hline
& & Social & Negative  & Disruption & & Social & Negative  & Disruption\\
& Unbalance&  disruption & triangle & triangle & Balance & stable & triangle & triangle \\
&games & games & games & games & games &games & preventing & preventing\\
& & \cite{MRS2024} & &  &  & & games  & games\\ \hline
{\sc Length}/{\sc Swidth}
& P   & P  & P& P   & NPH   & NPH     & NPH & NPH\\
{\sc Width}/{\sc Slength} 
& NPH  & NPH & NPH     &  NPH     & P   & P   & P & P\\\hline
{\sc IsDummy} 
& coNPC  & coNPC & P & P & coNPC & coNPC & P & P\\
{\sc IsPasser} 
& Never   & Never  &  Never     & Never     & P     & P & P &  P\\
{\sc IsVetoer} 
& P   & P & P     & P     & Never     & Never     & Never & Never\\
{\sc IsDictator} 
& Never   & Never & Never     & Never     & Never     & Never & Never & Never \\
{\sc IsCritical} 
& P   & P & P     & P     & P     & P     & P & P\\
{\sc AreSymmetric} 
& coNPC &  coNPC  & P & P & coNPC & coNPC & P & P\\\hline
{\sc IsProper} 
& P  & P  & P & P & coNPC & coNPC     & coNPC  & coNPC \\
{\sc IsStrong} 
& coNPC & coNPC & coNPC & coNPC & P & P & P & P\\\hline
{\sc Bval} 
& \#PC & \#PC & \#PC  & \#PC & \#PC   & \#PC  & \#PC & \#PC\\
{\sc SSval} 
& \#PC & \#PC & ?  & ? & \#PC  & \#PC  & ? & ?\\
$|\cW|$ or $|\cL|$ 
& \#PC & \#PC & \#PC  & \#PC & \#PC   & \#PC  & \#PC & \#PC \\\hline
{\sc Core} 
& P    & P & P     & P    & Empty      & Empty     & Empty  & Empty \\
\hline
\end{tabular}
\end{adjustbox}
\end{table}

This paper continues as follows. Section~\ref{sec:preliminaries} presents the fundamental concepts on signed graphs and simple games, including the parameters, properties and problems analyzed later. 
Section~\ref{sec:models} introduces the newly defined models of simple games on signed graphs, inspired by social disruption games.
The following sections analyze the computational complexity of the problems of interest for unbalance games (Section~\ref{sec:UGs}), negative triangle games (Section~\ref{sec:NTGs}), and disruption triangle games (Section~\ref{sec:DTGs}). Results for the dual games follow directly by definitions.
The paper concludes with Section~\ref{sec:conclusions}, summarizing the main findings and outlining directions for future work.

\section{Preliminaires}
\label{sec:preliminaries}

\subsection{Signed graphs}
\label{subsec:signed-graphs}

A \textit{graph} is a pair $G=(V,E)$, where $V$ is the set of \textit{vertices}, and $E\subseteq V\times V$ is the set of \textit{edges}. We restrict ourselves to simple undirected graphs, and without loops. 
When necessary, we use $V(G)$ and $E(G)$ to refer to the vertices and edges of graph $G$, respectively. Also, the \textit{size} of $V$ is $n=|V|$. Furthermore, given $S\subset V$, the \textit{subgraph of $G$ induced by} $S$ is the graph $G[S]=(S,E[S])$, where $E[S]=\{(a,b)\in E\mid a,b\in S\}$.

Given a graph $G=(V,E)$, a \textit{path} is a sequence of vertices $v_1v_2\ldots v_{k+1}$ with edges $l_1l_2\ldots l_k$, such that $l_i=(v_i,v_ {i+1})$ for all $i\in\{1,\ldots,k\}$ and no vertex is repeated (and, therefore, no edge is repeated either). We denote it as a $v_1$-$v_{k+1}$ path. An \textit{induced path} is a path $P=v_1v_2\ldots v_{k+1}$ such that $G[\{v_1,v_2,\ldots, v_{k+1}\}]$ coincides with $P$.

The path \textit{length} is $k$. A \textit{cycle} is a closed path, i.e., a path $v_1v_2\ldots v_{k+1}v_1$ whose starting and ending vertices coincide. An \textit{induced cycle} is a cycle $C=v_1v_2\ldots v_{k+1}v_1$ such that $G[\{v_1,v_2,\ldots, v_{k+1}\}]$ coincides with $C$. A \textit{chord} is an edge that is not part of a cycle but connects two vertices of a cycle. A \textit{chordless} cycle is a cycle without chords which indeed is equivalent to be an induced cycle. A \textit{triangle (graph)} is a cycle (graph) with only three vertices. Note that triangles are chordless.

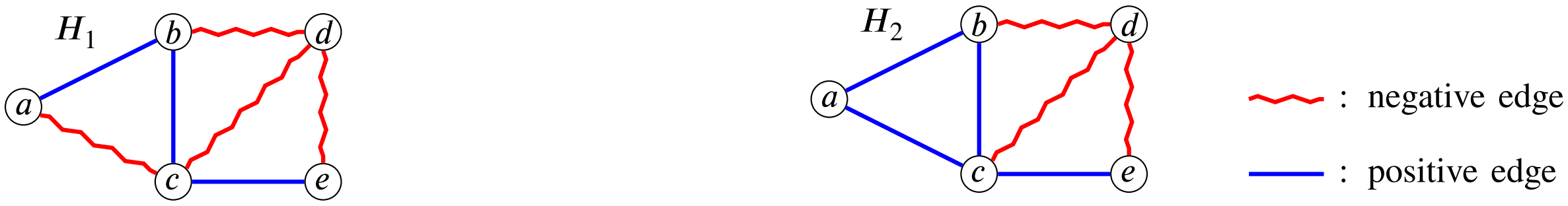
\begin{figure}[t]
    \centering
    \begin{tikzpicture}[scale=1.5]
      \node[draw,circle](A) at (0.0,0.5){}; 
      \node[draw,circle](B) at (1.0,1.0){};
      \node[draw,circle](C) at (1.0,0.0){};
      \node[draw,circle](D) at (2.0,1.0){};
      \node[draw,circle](E) at (2.0,0.0){};
      \node[text width=1ex] at (0.0,0.5){{\small $a$}};
      \node[text width=1ex] at (1.0,1.0){{\small $b$}};
      \node[text width=1ex] at (1.0,0.0){{\small $c$}};
      \node[text width=1ex] at (2.0,1.0){{\small $d$}};
      \node[text width=1ex] at (2.0,0.0){{\small $e$}};
      \draw[blue,very thick] (A)--(B);
      \draw[red, very thick, decorate, decoration={zigzag,amplitude=.3mm}] (A)--(C);
      \draw[blue,very thick] (B)--(C);
      \draw[red,very thick, decorate, decoration={zigzag,amplitude=.3mm}](B)--(D);
      \draw[blue,very thick] (C)--(E);
      \draw[red,very thick, decorate, decoration={zigzag,amplitude=.3mm}](D)--(E);
      \draw[red,very thick, decorate, decoration={zigzag,amplitude=.3mm}](C)--(D);
      \node[text width=3cm] at (1.2,1.0){{\small $H_1$}};
    \end{tikzpicture} 
    \hfill
    \begin{tikzpicture}[scale=1.5]
      \node[draw,circle](A) at (0.0,0.5){}; 
      \node[draw,circle](B) at (1.0,1.0){};
      \node[draw,circle](C) at (1.0,0.0){};
      \node[draw,circle](D) at (2.0,1.0){};
      \node[draw,circle](E) at (2.0,0.0){};
      \node[text width=1ex] at (0.0,0.5){{\small $a$}};
      \node[text width=1ex] at (1.0,1.0){{\small $b$}};
      \node[text width=1ex] at (1.0,0.0){{\small $c$}};
      \node[text width=1ex] at (2.0,1.0){{\small $d$}};
      \node[text width=1ex] at (2.0,0.0){{\small $e$}};
      \draw[blue,very thick] (A)--(B);
      \draw[blue,very thick] (A)--(C);
      \draw[blue,very thick] (B)--(C);
      \draw[blue,very thick] (C)--(E);
      \draw[red,very thick, decorate, decoration={zigzag,amplitude=.3mm}](D)--(E);
      \draw[red,very thick, decorate, decoration={zigzag,amplitude=.3mm}](B)--(D);
      \draw[red,very thick, decorate, decoration={zigzag,amplitude=.3mm}](C)--(D);
      \node[text width=3cm] at (1.2,1.0){{\small $H_2$}};
      \node[shape=coordinate](F) at (2.8,0){};
      \node[shape=coordinate](G) at (3.3,0){};
      \draw[blue, very thick] (F)--(G);
      \node[text width=3cm] at (4.4,0){{\small: positive edge}};
      \node[shape=coordinate](H) at (2.8,.5){};
      \node[shape=coordinate](I) at (3.3,.5){};
      \draw[red,very thick, decorate, decoration={zigzag,amplitude=.3mm}] (H)--(I);
      \node[text width=3cm] at (4.4,.5){{\small: negative edge}};
    \end{tikzpicture} 
    \caption{Two signed graphs $H_1$ and $H_2$. Straight (blue) lines represent positive edges, while zigzag (red) lines express negative edges.}
    \label{fig:example}
\end{figure}

A \textit{signed graph} is a tuple $G=(V,E,s)$, where $(V,E)$ is a graph, and $s:E\to\{+,-\}$ is a function that assigns a sign $s(e)\in\{+,-\}$ to each edge $e\in E$. 
We often use the notation $G=(V,E^+,E^-)$ reflecting the partition of $E(G)$ among positive and negative edges.
In a signed graph, a \textit{positive (resp. negative) cycle (or path)} is a cycle (or a path) where the product of the signs of all their edges is positive (resp. negative). Following~\cite{MRS2024}, a \textit{disruptor cycle} is a cycle with exactly one negative edge. Two examples of signed graphs, $H_1$ and $H_2$, are depicted in Figure~\ref{fig:example}. In $H_1$, $acba$ is a negative cycle (in fact, a negative triangle) and also a disruptor cycle, while $acedba$ is a negative cycle but not a disruptor cycle. The graph $H_2$ has neither negative cycles nor disruptor cycles.

A signed graph is \textit{structural balanced} (or just \textit{balanced}) if it does not contain negative cycles. 
The following known result characterizes balanced graphs.

\begin{theorem}[\cite{Harary1953}]
\label{th:T1}
    A signed graph is balanced if and only if the vertices can be partitioned into two subsets such that the positive edges of the graph connect vertices of the same subset, and the negative edges connect vertices of different subsets. 
\end{theorem}

Therefore, in a balanced graph, friends and enemies are structurally well differentiated into two non-conflicting clusters. Using this characterization, a linear time algorithm to determine whether a signed graph is balanced was provided by~\cite{Harary1980}.

A generalization of structural balance is the notion of \textit{social stability} or \textit{clusterability}. A signed graph is \textit{socially stable} or \textit{clusterable} when its vertices can be partitioned into a finite number of clusters in such a way that edges in $(E^+)$ connect two vertices in the same cluster, and edges in $(E^-)$ connect two vertices in different clusters.

Clusterability can be checked in polynomial time as it is enough to compute the connected components of the graph $(V,E^+)$ and check that no edge in $E^-$ has its endpoints in the same connected component. The following known result characterizes clusterable graphs in terms of cycle properties.

\begin{theorem}[\cite{Davis1967}]
\label{th:T2}
    A signed graph is clusterable if and only if it does not contain a disruptor cycle.
\end{theorem}

Note that a graph that is not clusterable is also unbalanced. From the above, it is clear that a signed graph that has no cycles is balanced (and therefore, clusterable). That is why signed graphs without cycles have been called \textit{vacuously clusterable}~\cite{Cartwright1956}. Also from the previous result, it follows that the smallest network structure that is neither balanced nor clusterable is a triangle graph with one negative and two positive edges. Note also that any graph containing this triangle will also be unbalanced/non-clusterable.

It is well known that there are polynomial time algorithms for checking whether a signed graph $G$ is balanced~\cite{Harary1980}, clusterable~\cite{Harary1980,MRS2024}, or negative triangle freeness.

\subsection{Simple games}
\label{sec:SGs}
Let $N$ be a finite set, $\cP(N)$ denotes its power set.
A \textit{simple game} is a pair $\Gamma=(N,\cW)$, where $N=\{1,\ldots,n\}$ is a finite set of \textit{players} and $\cW\subseteq\cP(N)$ is a monotonic set of \textit{winning coalitions}.
The complement of $\cW$ is the set of \textit{losing coalitions} $\cL$, i.e., $\cL=\cP(N)\setminus\cW$. By monotonicity, $\cWm=\{S\in\cW\mid \forall i\in N, S\setminus\{i\}\in\cL\}$ is the set of \textit{minimal winning coalitions}, and $\cLM=\{S\in\cL\mid \forall i\in N, S\cup\{i\}\in\cW\}$ the set of \textit{maximal losing coalitions}.
Note that $|\cW|=2^n-|\cL|$. 
Any of these set families, $\cW$, $\cL$, $\cWm$, or $\cLM$, determine uniquely the game $\Gamma$ and constitute one of the usual forms of representation for simple games~\cite{TZ99}, although the size of the representation is not, in general, polynomial in the number of players~\cite{MRS15b}.
When there is no risk of confusion, we usually describe sets without brackets and comas, e.g., we write $abc$ instead of $\{a,b,c\}$.

Every simple game has an associated dual game. Let $\Gamma=(N,\cW)$ be a simple game, its \textit{dual} is the simple game $\Gamma^d=(N,\cW^d)$ such that $\cW^d=\{S\subseteq{}N\mid N\setminus{}S\not\in{}\cW\}$.
$\Gamma$ is said to be \textit{self-dual} or \textit{decisive} if $\Gamma=\Gamma^d$.

Now, we recall some definitions from~\cite{TZ99,Azi09}. Let $\cP_k(N)=\{S\in\cP(N)\mid |S|=k\}$.
First, for a simple game $\Gamma=(N,\cW)$, we consider the following parameters:\footnote{Note that \cite{MRS15} consider $\textit{width}(\Gamma)=\max\{|S|\mid S\in\cL\}$ and $\textit{swidth}(\Gamma)=\max\{k\in\mathbb{N}\mid\cP_k(N)\subseteq\cL\}$, but here we maintain the definitions of \cite{MRS2024}.}
\begin{itemize}
    \item \textit{Length}: minimum size of a winning coalition, i.e., $\textit{length}(\Gamma)=\min\{|S|\mid S\in\cW\}$.
    
    \item \textit{Width}: minimum size of complements of losing coalitions, i.e., $\textit{width}(\Gamma)=\min\{|S|\mid N\setminus{}S\in\cL\}=n-\max\{|S|\mid S\in\cL\}$ (see \cite{Ram90} or \cite[Def.10.4]{Azi09}).

    \item \textit{Strict length}: minimum size for which all the coalitions win, i.e., $\textit{slength}(\Gamma)=\min\{k\in\mathbb{N}\mid\cP_k(N)\subseteq\cW\}$.

    \item \textit{Strict width:} $n$ minus the maximum size for which all the coalitions lose, i.e., 
    $\textit{swidth}(\Gamma)=n-\max\{k\in\mathbb{N}\mid\cP_k(N)\subseteq\cL\}$.
\end{itemize}

Note that, from the definitions, $\textit{length}(\Gamma)=n-(\textit{swidth}(\Gamma)-1)$ and  $\textit{width}(\Gamma)=n-(\textit{slength}(\Gamma)-1)$ (see \cite{MRS2024}).

Next, for  a simple game $(N,\cW)$, a player $i\in N$ is:
\begin{itemize}
    \item a \textit{dummy} if $i\in S$ implies $S\notin\cW^m$, i.e., $i\notin S$ for all $S\in\cWm$;
    \item a \textit{passer} if $i\in S$ implies $S\in\cW$, i.e., $\{i\}\in\cW^m$;
    \item a \textit{vetoer} if $S\in\cW$ implies $i\in S$, i.e., $N\setminus\{i\}\in\cL$;
    \item a \textit{dictator} if $i\in S\Leftrightarrow S\in\cW$, i.e., iff it is passer and vetoer, i.e., iff $\cW^m=\{\{i\}\}$;
    \item \textit{critical} in coalition $S\subseteq N$ if $i\in S\in\cW$ and $S\setminus\{i\}\in\cL$;
    \item \textit{symmetric} with $j\in N$ if, for all $S\subseteq N\setminus\{i,j\}$, $S\cup\{i\}\in\cW\Leftrightarrow S\cup\{j\}\in\cW$.
\end{itemize}

A standard way to assess players' relevance is via power indices, notably the Banzhaf and Shapley-Shubik values. The Banzhaf value counts the coalitions in which a player is critical.
In a sequential formation of a coalition, a player is said to be a \textit{pivot} if its addition turns a losing coalition into a winning one.
The Shapley-Shubik value counts the permutations in which a player is a pivot. Formally, given a player $i\in N$: 
\begin{itemize}
    \item The \textit{Banzhaf value} of $i$ is $\textsc{Bval}(i) = |\{S\in\cL\,\mid\,S\cup\{i\}\in\cW\}|$.
    \item The \textit{Shapley-Shubik value} of $i$ is
\begin{align*}
    \textsc{SSval}(i)&=\sum\limits_{\substack{S \in \mathcal{L} \\ S \cup \{i\} \in \mathcal{W}}}  \frac{|S|!\,(n-(|S|+1))!}{n!}\\
    &=
\sum\limits_{k=0}^{n-1}
\frac{k!\,(n-(k+1))!}{n!}\,
|\{S\mid
|S|=k\text{\ and\ }
S\in\mathcal{L} \text{\ and\ }
S\cup\{i\}\in\cW\}|\,.
\end{align*}

\end{itemize}

Furthermore, a simple game $(N,\cW)$ is:
\begin{itemize}
    \item \textit{proper}, if for each $S\in\cW$, $N\setminus S\in\cL$;
    \item \textit{strong}, if for each $S\in\cL$, $N\setminus S\in\cW$;
    \item \textit{decisive} or \textit{self-dual} if $S\in\cW\Leftrightarrow N\setminus S\in\cL$, i.e., iff it is proper and strong.
\end{itemize}

By definition, several properties translate to the dual property on the dual graph (see also \cite{TZ99,Azi09,MACHOVER2014,MRS15}).

\begin{proposition}
\label{prop:dual1}
Let $\Gamma=(N,\cW)$ be a simple game.
    \begin{enumerate}
        \renewcommand{\labelenumi}{(\roman{enumi})}
        \item $\text{length}(\Gamma) = \text{width}(\Gamma^d)$ and $\text{width}(\Gamma) = \text{length}(\Gamma^d)$. 
        \item $\text{slength}(\Gamma) = \text{swidth}(\Gamma^d)$ and $\text{swidth}(\Gamma) = \text{slength}(\Gamma^d) $. 
        \item $\Gamma$ is proper iff $\Gamma^d$ is strong.
        \item $\Gamma$ is strong iff $\Gamma^d$ is proper.
    \end{enumerate}
\end{proposition}

\begin{proposition}
\label{playersduals}
    Let $\Gamma = (N, \cW)$ be a simple game and let $i\in N$.
    \begin{enumerate}
        \renewcommand{\labelenumi}{(\roman{enumi})}
        \item $i$ is a dummy in $\Gamma$ iff $i$ is a dummy in $\Gamma^d$.
        \item $i$ is a passer in $\Gamma$ iff $i$ is a vetoer in $\Gamma^d$.
        \item $i$ is a vetoer in $\Gamma$ iff $i$ is a passer in $\Gamma^d$.
        \item $i$ is a dictator in $\Gamma$ iff $i$ is a dictator in $\Gamma^d$.
        \item $i$ is critical for a coalition $S$, with $i \in S$, in $\Gamma$ iff $i$ is critical for $(N\setminus S) \cup \{i\}$ in $\Gamma^d$.
        \item $i,j$ are symmetric in $\Gamma$ iff $i,j$ are symmetric in $\Gamma^d$.
    \end{enumerate}
\end{proposition}

The \textit{core} of a cooperative game is the set of stable payoff allocations, i.e., those where no coalition has an incentive to break away as they cannot achieve a better outcome on their own. It represents efficient distributions, where the value of the grand coalition $N$ is shared among participants while ensuring that each player and possible coalition receives at least their valuation. It is well known that, in simple games, since the value of any winning coalition is 1 and of any losing coalition is 0, the core coincides with those payoff allocation assigning zero to the no vetoers~\cite{CEW12}. So computing the core reduces to identifying the set of vetoers, or the set of passers in the dual game.

In the following, we use \textsc{Par} as the name of the problem of computing the parameter \textit{Par}. We get in this way the problems {\sc Length}, {\sc Swidth}, {\sc Width} and {\sc Slength}. For a property $P$ we use the name \textsc{IsP} for the corresponding decision problem. For the above properties we get the {\sc IsDummy}, {\sc IsPasser}, {\sc IsVetoer}, {\sc IsDictator}, {\sc IsCritical}, {\sc IsProper}, {\sc IsStrong}, and {\sc IsDecisive} problems. In particular, we use {\sc AreSymmetric} for the corresponding decision problem regarding two players.
{\sc Bval} and {\sc SSval} are the problems of computing the Banzhaf value and the Shapley-Shubik value, respectively, of a given player. 
Finally, {\sc Core} is the problem of computing the core, as stated by \cite{BP10,CEW12}.

\section{Simple games for social imbalance}
\label{sec:models}

This section introduces a set of graph-based models of simple games designed to analyze tension structures within a social network using tools from game theory. These models complement the social disruption games introduced by~\cite{MRS2024}. 

\begin{definition}
\label{def:unbalance-game}
    Let $G=(V,E^+,E^-)$ be a signed graph, a game $(V,\cW)$ is:
    \begin{itemize}
    \item an \emph{unbalance game} $\cU(G)$ when $\cW=\{S\subseteq V\mid G[S]$ is unbalanced$\}$.
    Therefore, a coalition $S\in \cW$ if $G[S]$ contains a negative cycle.
    \item a \emph{social disruption game} $\cD(G)$ when $\cW=\{S\subseteq V\mid G[S]$ is not clusterable$\}$.
    Therefore, a coalition $S\in \cW$ if $G[S]$ contains a disruptor cycle.
    \item a \emph{negative triangle game} $\cNT(G)$ when $\cW=\{S\subseteq V \mid G[S]$ contains a negative triangle$\}$.
    \item a \emph{disruption triangle game} $\cDT(G)$ when $\cW=\{S\subseteq V \mid G[S]$ contains a disruptor triangle$\}$.
    \end{itemize}
\end{definition}

From the definition, since the properties of having a negative cycle, a disruptor cycle, or a negative triangle are monotone, it follows that $\cU(G)$, $\cD(G)$, $\cNT(G)$ and $\cDT(G)$ are simple games.

\begin{figure}[t]
    \centering
    \begin{tikzpicture}[scale=1.5]
      \node[draw,circle](A) at (0.0,0.5){}; 
      \node[draw,circle](B) at (1.0,1.0){};
      \node[draw,circle](C) at (1.0,0.0){};
      \node[draw,circle](D) at (2.0,1.0){};
      \node[draw,circle](E) at (2.0,0.0){};
      \node[draw,circle](F) at (3.0,0.5){};
      \node[text width=1ex] at (0.0,0.5){{\small $a$}};
      \node[text width=1ex] at (1.0,1.0){{\small $b$}};
      \node[text width=1ex] at (1.0,0.0){{\small $c$}};
      \node[text width=1ex] at (1.99,1.0){{\small $d$}};
      \node[text width=1ex] at (2.0,0.0){{\small $e$}};
      \node[text width=1ex] at (3.0,0.5){{\scriptsize $f$}};
      \draw[red,very thick, decorate, decoration={zigzag,amplitude=.3mm}] (A)--(B);
      \draw[red,very thick, decorate, decoration={zigzag,amplitude=.3mm}] (A)--(C);
      \draw[red,very thick, decorate, decoration={zigzag,amplitude=.3mm}] (B)--(C);
      \draw[blue,very thick] (B)--(D);
      \draw[blue,very thick] (C)--(E);
      \draw[blue,very thick] (D)--(E);
      \draw[red,very thick, decorate, decoration={zigzag,amplitude=.3mm}] (D)--(F);
      \draw[blue,very thick] (E)--(F);
      \node[text width=3cm] at (1.2,1.0){{\small $H_3$}};
      \node[shape=coordinate](F) at (3.8,0){};
      \node[shape=coordinate](G) at (4.3,0){};
      \draw[blue, very thick] (F)--(G);
      \node[text width=3cm] at (5.4,0){{\small: positive edge}};
      \node[shape=coordinate](H) at (3.8,.5){};
      \node[shape=coordinate](I) at (4.3,.5){};
      \draw[red,very thick, decorate, decoration={zigzag,amplitude=.3mm}] (H)--(I);
      \node[text width=3cm] at (5.4,.5){{\small: negative edge}};
    \end{tikzpicture} 
    \caption{Example of a signed graph to define different simple games for social imbalance.}
    \label{fig:signed-graph}
\end{figure}
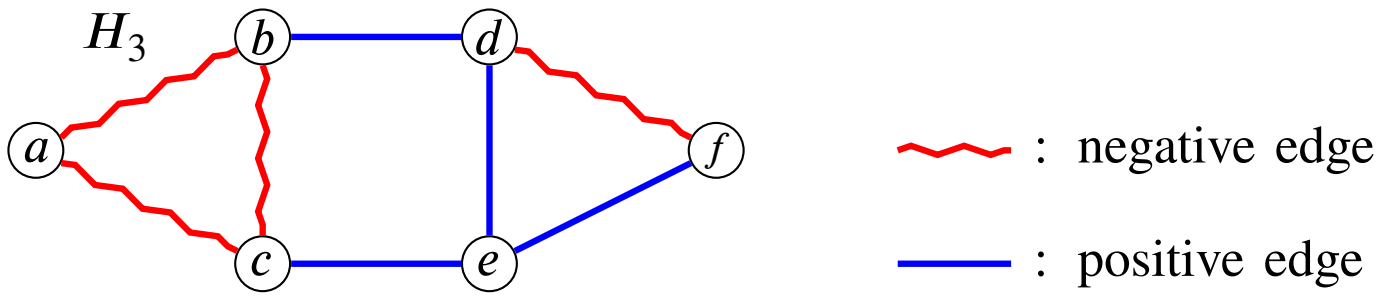

For example, the signed graph $H_3$ in Figure~\ref{fig:signed-graph} defines the unbalance game $\cU(H_3)=(abcdef,\cW)$ with $\cW=\{abc,$ $abcd,$ $abce,$ $abcf,$ $abcde,$ $abcdf,$ $abcef,$ $abcdef,$ $bcde,$ $bcdef,$ $def,$ $adef,$ $abdef,$ $acdef,$ $bdef,$ $cdef\}$ and $\cW^m=\{abc, bcde, def\}$;
the social disruption game $\cD(H_3)$ with $\cW^m=\{bcde, def\}$;
the negative triangle game $\cNT(H_3)$ with $\cW^m=\{abc, def\}$, and
the disruption triangle game $\cDT(H_3)$ with $\cW^m=\{def\}$.
Note that if, for instance, all the edges in $H_3$ were positive, then it would not contain negative cycles and the corresponding games would be $(V,\emptyset)$,
which is a trivial game.
In particular, $H_2$ of Figure~\ref{fig:example} verifies $\cU(H_2)=\cD(H_2)=\cNT(H_2)=\cDT(H_2)=(abcde, \emptyset)$.

As checking whether a signed graph $G$ is balanced, clusterable, or negative triangle freeness can be done in polynomial time (see Section~\ref{subsec:signed-graphs}), in all the games defined above, we can check if a coalition $S$ is winning in polynomial time. Observe that we have avoided intermediate possibilities in which clustering into a predetermined number $k$ of clusters is required. In such cases, it is easy to see that, for fixed $k$, deciding whether a signed graph is $k$-clusterable is an NP-complete problem~\cite{Zasl2010}.

In the previous games, a coalition wins if the induced subgraph breaks some type of stability (structural balance or clusterability). However, for some problems it would be interesting to consider as winners those coalitions whose removal guarantees the desired property in the remaining network.

\begin{definition}
\label{def:balance-game}
    Let $G=(V,E^+,E^-)$ be a signed graph, a game $(V,\cW)$ is:
    \begin{itemize} 
    \item a \textit{balance game} $\cB(G)$ when $\cW=\{S\subseteq V\mid G[V\setminus S]$ is balanced$\}$.
    Therefore, removing some $S\in\cW$ from $G$ leaves a graph without negative cycles.
    \item a \textit{social stable game} $\cS(G)$ when $\cW=\{S\subseteq V\mid G[V\setminus S]$ is clusterable$\}$.
    Therefore, removing some $S\in\cW$ from $G$ leaves a graph without disruptor cycles.
    \item a \textit{negative triangle preventing game} $\cPNT(G)$ when $\cW=\{S\subseteq V\mid G[V\setminus S]$ is negative triangle free$\}$.
    \item a \textit{disruption triangle preventing game} $\cPDT(G)$ when $\cW=\{S\subseteq V\mid G[V\setminus S]$ is disruptor triangle free$\}$.
    \end{itemize}
\end{definition}

From the definition, since the properties of being negative-cycle-free, disruptor-cycle-free, negative-triangle-free or disruptor-triangle-free hold for any subgraph of a balanced graph, a clusterable graph, a negative-triangle-free graph, or a disruptor-triangle-free graph it follows that $\cB(G)$, $\cS(G)$, $\cPNT(G)$, and $\cPDT(G)$ are simple games.

For example, for $V=\{a,b,c,d,e,f\}$, the signed graph $H_3$ in Figure~\ref{fig:signed-graph} defines
the balance game $\cB(H_3)=(V, \cW)$ with $\cW^m=\{ad, ae, bd, be, bf, cd, ce, cf\}$;
the social stable game $\cS(H_3)$ with $\cW^m=\{d,$ $e,$ $bf,$ $cf\}$;
the negative triangle preventing game $\cPNT(H_3)$ with $\cW^m=\{ad, ae, af, bd, be, bf, cd, ce, cf\}$; and
the disruption triangle preventing game $\cPDT(H_3)$ with $\cW^m=\{d, e, f\}$. Note that if, for instance, all the edges in $H_3$ were positive, it would not have negative cycles, so $\cB(H_3)=\cS(H_3)=\cPNT(H_3)=\cPDT(H_3)=(V,\cP(V))$.

From the definitions of the games and its dual, we have the following.

\begin{proposition}
    Let $G=(V, E^+, E^-)$ be a signed graph, then $\cB(G)=\cU(G)^d$,  $\cS(G)=\cD(G)^d$, $\cPNT(G)=\cNT(G)^d$ and $\cPDT(G)=\cDT(G)^d$.
\end{proposition}

According to the previous proposition, the identity function on signed graphs can be used to reduce the \textsc{IsP} problem for a family of games to the \textsf{IsQ} problem on the corresponding dual family, whenever \textsf{P} and \textsf{Q} are dual properties (see Propositions~\ref{prop:dual1} and~\ref{playersduals}).
Since the dual of the dual is the original game, the reduction works in both directions. For instance, \textsc{IsVeto} for unbalance games is polynomial time equivalent to \textsc{IsPasser} on balance games. A similar equivalence holds for the computation of dual parameters, yielding corresponding problems on dual families.

The parameters and properties of social disruption games have been studied by~\cite{MRS2024}. In the following sections, we conduct the study for unbalance, negative triangle, and disruption triangle games. By using duality, these results extend to the remaining families of games in Definition~\ref{def:balance-game}.

\section{Unbalance games}
\label{sec:UGs}

In this section, we focus on the study of parameters and properties of unbalance games. Note that in a signed graph, a negative cycle has at least three vertices. As a trivial consequence of this observation, we obtain the following result.

\begin{theorem}
\label{th:passers}
    Unbalance games have neither passers nor dictators.
\end{theorem}

Our next result shows that induced negative cycles are the relevant irreducible structures for unbalance games.

\begin{proposition}\label{prop:mW}
Let $G=(V,E^+,E^-)$ be a signed graph, $\cU(G)= (N,\cW)$ and $S\in \cW$. $S\in\cWm$ if and only if $G[S]$ is an induced negative cycle.
\end{proposition}

\begin{proof}
$\Leftarrow)$ If $G[S]$ is an induced negative cycle, $S\in\cW$. Moreover, as $G[S]$ has no chords, for any $a\in S$, $G[S\setminus\{a\}]$ is no longer a cycle. Therefore, $S\in\cWm$.

$\Rightarrow)$ By contraposition, if $S\in\cW$ and $G[S]$ is not an induced negative cycle, there exists $S'\subset{}S$ such that $G[S']$ is an induced negative cycle. Therefore, $S\notin \cWm$.
\end{proof}

Now, we present some complexity results related to the parameters and properties of unbalance games.

\begin{theorem}
    The {\sc Length} and {\sc Swidth} problems are polynomial-time solvable for unbalance games.
\end{theorem}

\begin{proof}
In \cite{Iwata2022} was shown that there exists a strongly polynomial-time algorithm to compute a shortest non-zero $s$-$t$ path in graphs whose weights take non-negative values in a prespecified group.

In our case, by assigning weight 0 to positive edges and weight 1 to negative edges, and by taking $\mathbb{Z_2}$ as the underlying group, a zero path is a positive path, whereas a non-zero path is a negative path. Since all arithmetic operations in $\mathbb{Z_2}$ take constant time, an $s$-$t$ negative path can be computed in polynomial time.

To compute the minimum winning coalition size, we start by computing, for every vertex $u\in V$, a shortest non-zero $u$-$u$ path. This yields a shortest negative cycle through each vertex. The shortest among these negative cycles must be an induced cycle of minimum length. Consequently, its size equals the {\sc Length} of the game, which can therefore be computed in polynomial time.
\end{proof}

\begin{theorem}
    The {\sc Width} and {\sc Slength} problems are NP-hard for unbalance games.
\end{theorem}

\begin{proof}
Finding a maximal losing coalition of maximum size in an unbalance game is equivalent to finding the largest induced subgraph that is balanced. The second problem is known as the \textsc{Maximum Induced Balanced Subgraph} problem and it is known to be NP-hard~\cite{Marinelli2016}. Therefore, the {\sc Width } and the {\sc Slength} problems are NP-hard.
\end{proof}

\begin{theorem}\label{thm:VetCrit}
    The {\sc IsVetoer}, {\sc IsCritical}, {\sc IsProper}, and {\sc Core} problems are polynomial-time solvable for unbalance games.
\end{theorem}

\begin{proof}
Let $G=(V,E^+,E^-)$ be a signed graph. To decide if $i\in{}V$ is a vetoer in $\cU(G)$, we can decide if $V\setminus\{i\}$ is a losing coalition, by checking whether the graph $G[V\setminus\{i\}]$ is balanced, which, as we have mentioned before, can be done in polynomial time~\cite{Harary1980}.

To decide if $i$ is critical in a coalition $S$ we have to check that $i$ is a vetoer in $\cU(G[S])$. So, the property can be checked in polynomial time.

Finally, observe that an unbalance game $\cU(G)$ is not proper iff we can find two disjoint winning coalitions. This is equivalent to find two disjoint negative cycles in $G$. This last property is known to be solvable in polynomial time~\cite{Hoch06}.
\end{proof}

\begin{theorem}
The \textsc{IsDummy} and \textsc{AreSymmetric} problems are coNP-complete for unbalance games.
\end{theorem}
 
\begin{proof}
Membership in coNP follows from the definitions.
To show hardness, we provide polynomial-time reductions from the following NP-complete \textsc{InducedOddPath} problem~\cite{Bienstock85}: given a graph $G=(V,E)$ and two vertices $u$ and $v$, does there exist an induced $u$-$v$ path of odd length?

From $G=(V,E)$ and $u,v\in V$, $u\neq v$, we construct the signed graph $H=(V\cup \{x\}, \{(u,x), (x,v)\}, E)$ where $x\notin V$. Recall that $x$ is not a dummy in $\cU(H)$ iff it belongs to a minimal winning coalition. By Proposition~\ref{prop:mW}, this is equivalent to $x$ being part of an induced negative cycle. Since all edges in $E$ are negative in $H$, to decide if $x$ is not dummy in $H$ is equivalent to having a $u$-$v$ induced odd path in $G$. Hence, \textsc{IsDummy} is coNP-complete.

From $G=(V,E)$ and $u,v\in V$, $u\neq v$, we construct the signed graph $F=(V\cup \{x,y\}, \{(u,x), (x,v)\}, E)$ where $x,y\not\in V$. If there is a $u$-$v$ induced odd path $P$ in $G$, $V(P)\cup \{x\}$ is a winning coalition in $\cU(F)$. However, by construction, $F[V(P)\cup \{y\}]$ does not contain any negative cycle, so $V(P)\cup \{y\}$ is a losing coalition. Hence, $x$ and $y$ are not symmetric in $\cU(F)$.

Now assume there is no $u$-$v$ induced odd path $P$ in $G$. Let us show that in this case, $x$ and $y$ are symmetric players in $\cU(F)$. Let $S\subseteq V$. If $S$ is winning, both $S\cup\{x\}$ and $S\cup\{y\}$ are winning coalitions. If $S$ is losing, then $S\cup\{y\}$ loses. But $S\cup\{x\}$ only might win if $u,v\in S$ and there exists a $u$-$v$ odd path in $G[S]$; but this is a contradiction, so $S\cup\{x\}$ also loses. We conclude that $x$ and $y$ are symmetric in $\cU(F)$.

As the constructions can be computed in polynomial time, the claim follows.
\end{proof}

Our next result uses a reduction from a generalization of the homomorphism problem to signed graphs studied in~\cite{BFHN17}. Let us first introduce some terminology.

Recall that given two graphs $G$ and $H$, a homomorphism from $G$ to $H$ is a mapping $\Phi: V(G) \to V(H)$ such that if two vertices $u$ and $v$ are adjacent in $G$, then their images $\Phi(u)$ and $\Phi(v)$ are adjacent in $H$. Often, $G$ is a graph without loops, while $H$ may contain loops. For a fixed graph $H$, the \textit{$H$-homomorphism problem} asks whether, given a graph $G$, there is a homomorphism from $G$ to $H$.

The natural extension of this idea to signed graphs is to additionally require that the homomorphism preserves the signs of edges. Formally, a \emph{sign-preserving homomorphism} from a signed graph $G$ to a signed graph $H$ is a mapping $\Phi: V(G) \to V(H)$ such that, for $(u,v)\in E^+(G)$, $(\Phi(u),\Phi(v))\in E^+(H)$, and for $(u,v)\in E^-(G)$, $(\Phi(u),\Phi(v))\in E^-(H)$. 
The signed graph $H$ might have loops and multiple edges, i.e., connections via both positive and negative edges. 
For a fixed signed graph $H$, the \textit{$H$-signed homomorphism problem} ask whether, given a signed graph $G$, there exists a sign-preserving homomorphism from $G$ to $H$.

According to \cite[Th 4.1]{BFHN17}, there is a reduction mechanism that transfers NP-hardness from the homomorphism problem for undirected graphs to the homomorphism problem for signed graphs.
The transfer constructions require another signed graph $I$ used as \textit{indicator} such that we can fix two vertices $i,j \in V(I)$, such that $I$ admits a signed automorphism mapping $i$ to $j$ and vice versa.
From $I$, $i,j\in{}V(I)$, and $H$, the undirected graph $G=G(I,i,j,H)$ is constructed as follows: $V(G)=V(H)$ and $(u,v)\in{}E(G)$ when there is a sign-preserving homomorphism $\Phi_{(u,v)}$ from $I$ to $H$ such that $\Phi_{(u,v)}(i)=u$ and $\Phi_{(u,v)}(j)=v$.
In \cite[Th 4.1]{BFHN17} (attributed to \cite{HN90}) is stated that, if the $G(I,i,j,H)$-homorphism problem is NP-hard, the $H$-signed homomorphism problem is NP-hard.

Considering the above, we are able to present the following result.

\begin{theorem}
\label{th:IsStrong}
The \textsc{IsStrong} problem is coNP-complete for unbalance games.
\end{theorem}

\begin{proof}
Membership in coNP follows from the definition. Let $G$ be a signed graph. Note that $\cU(G)$ is not strong iff $V(G)$ can be partitioned into two sets $V_1, V_2$ such that both $G[V_1]$ and $G[V_2]$ are balanced.

Consider the signed graph $H$ in Figure~\ref{fig:IsStrong-H}. Let us show that $\cU(G)$ is not strong iff there is a sign-preserving homomorphism from $G$ to $H$.

\begin{figure}[t]
\centering
\begin{subfigure}{0.26\linewidth}
     \centering
      \begin{tikzpicture}[every loop/.style={}]
      \node[draw,circle]
      (A) at (0.0,3.0){a} edge [blue,in=120,out=60,loop,very thick] ();
      \node[draw,circle]
      (C) at (2.0,3.0){c} edge [blue,in=120,out=60,loop,very thick] ();
      \node[draw,circle]
      (B) at (0.0,1.0){b} edge [blue,in=-120,out=-60,loop,very thick] ();
      \node[draw,circle]
      (D) at (2.0,1.0){d} edge [blue,in=-120,out=-60,loop,very thick] ();
      \path[-, very thick, blue] 
      (A) edge [bend left=15] (C);
      \path[-, very thick, blue] 
      (B) edge [bend left=-15] (C);
      \path[-, very thick, blue] 
      (B) edge [bend left=-15] (D);
      \path[-, very thick, blue] 
      (A) edge [bend left=-15] (D);
      \draw[red, very thick, decorate, decoration={zigzag,amplitude=.3mm}] (A)--(D);
      \draw[red, very thick, decorate, decoration={zigzag,amplitude=.3mm}] (A)--(C);
      \draw[red, very thick, decorate, decoration={zigzag,amplitude=.3mm}] (A)--(B);
      \draw[red, very thick, decorate, decoration={zigzag,amplitude=.3mm}] (B)--(C);
      \draw[red, very thick, decorate, decoration={zigzag,amplitude=.3mm}] (B)--(D);
      \draw[red, very thick, decorate, decoration={zigzag,amplitude=.3mm}] (C)--(D);
      \end{tikzpicture} 
    \caption{Signed graph $H$.}
    \label{fig:IsStrong-H}
 \end{subfigure}
 \hfill
 \begin{subfigure}{0.26\linewidth}
      \centering
      \begin{tikzpicture}[every loop/.style={}]
      \node[draw,circle, fill = orange]
      (1) at (0.0,3.0){1} edge [blue,in=120,out=60,loop,very thick] ();
      \node[draw,circle, fill = cyan]
      (2) at (2.0,3.0){2} edge [blue,in=120,out=60,loop,very thick] ();
      \node[draw,circle,fill = yellow]
      (3) at (0.0,1.0){3} edge [blue,in=-120,out=-60,loop,very thick] ();
      \node[draw,circle,fill = green]
      (4) at (2.0,1.0){4} edge [blue,in=-120,out=-60,loop,very thick] ();
      \draw[blue,very thick] (1)--(2);
      \draw[blue,very thick] (3)--(4);
      \draw[red, very thick, decorate, decoration={zigzag,amplitude=.3mm}] (1)--(3);
      \draw[red, very thick, decorate, decoration={zigzag,amplitude=.3mm}] (1)--(4);
      \draw[red, very thick, decorate, decoration={zigzag,amplitude=.3mm}] (2)--(3);
      \draw[red, very thick, decorate, decoration={zigzag,amplitude=.3mm}] (2)--(4);
      \end{tikzpicture} 
    \caption{Signed graph $I$.}
    \label{fig:IsStrong-I}
 \end{subfigure}
 \hfill
 \begin{subfigure}{0.46\linewidth}
    \begin{tabular}{c@{\,}c}
      \begin{tabular}{c}
      \begin{tikzpicture}[every loop/.style={}]
      \node[draw,circle](1) at (0.0,3.0){a};
      \node[draw,circle](2) at (2.0,3.0){c};
      \node[draw,circle](3) at (0.0,1.0){b};
      \node[draw,circle](4) at (2.0,1.0){d};
      \draw[very thick] (1)--(2);
      \draw[very thick] (1)--(3);
      \draw[very thick] (1)--(4);
      \draw[very thick] (2)--(3);
      \draw[very thick] (2)--(4);
      \draw[very thick] (3)--(4);
      \end{tikzpicture}
      \end{tabular}
    & \footnotesize{
    \begin{tabular}{c@{\,}|@{\,}c@{\,}c@{\,}c@{\,}c@{\,}}
      & 1 & 2 & 3 & 4\\
     \hline
     $\Phi_{(a,b)}$ & $a$ & $a$ & $b$ & $b$\\
     $\Phi_{(a,c)}$ & $a$ & $c$ & $d$ & $c$\\
     $\Phi_{(a,d)}$ & $a$ & $b$ & $d$ & $d$\\
     $\Phi_{(b,c)}$ & $b$ & $b$ & $c$ & $c$\\
     $\Phi_{(b,d)}$ & $b$ & $c$ & $a$ & $d$\\
     $\Phi_{(c,d)}$ & $c$ & $c$ & $d$ & $d$
    \end{tabular}}
    \end{tabular}
      \vspace{5ex}
    \caption{Graph $G(I,1,4,H)$.}
    \label{fig:IsStrong-I(H)}
 \end{subfigure}
 \caption{Signed graphs described in the proof of Theorem~\ref{th:IsStrong}, and a sign-preserving homomorphisms for each edge in $G(I,1,4,H)$.}
 \label{fig:IsStrong}
\end{figure}

Assume that $\cU(G)$ is not strong and consider a partition $(V_1,V_2)$ of $V(G)$ inducing two balanced subgraphs. Then, we can find a partition $(V_1^1,V_1^2)$ of $V_1$ and a partition $(V_2^1,V_2^2)$ of $V_2$ such that there are no negative edges connecting two vertices in the same set. Therefore, for each $u\in V(G)$, the mapping 
$$ \Phi(u) = \begin{cases} 
         a & \text{ if } u\in V_1^1\\
         b & \text{ if } u\in V_1^2\\
         c & \text{ if } u\in V_2^1\\
         d & \text{ if } u\in V_2^2
         \end{cases} $$ 
is a sign-preserving homomorphism $\Phi$ from $G$ to $H$. 

On the other hand, if $\Phi$ is a sign-preserving homomorphism from $G$ to $H$, the subgraphs $G[\Phi^{-1}(a)\cup \Phi^{-1}(b)]$ and $G[\Phi^{-1}(c)\cup \Phi^{-1}(d)]$ are balanced. Therefore, $\cU(G)$ is not strong.

Next, consider the graphs $H$ and $I$ in Figures~\ref{fig:IsStrong-H} and~\ref{fig:IsStrong-I}, respectively, where $I$ acts as our indicator. Setting $i=1$ and $j=4$, it is easy to see that the mapping $\Phi(1)=4$, $\Phi(4)=1$, $\Phi(2)=3$ and $\Phi(3)=2$ is a signed automorphism in $I$ mapping $1$ to $4$ and vice versa.
The signed preserving homomorphisms showing that $G(I,1,4,H)= K_4$ are given in Figure~\ref{fig:IsStrong-I(H)}.
As the 4-coloring problem is NP-hard~\cite{Garey1976}, our claim follows.
\end{proof}

We finish this section with some results regarding counting problems.

\begin{proposition}
    Counting the number of winning (losing) coalitions, the {\sc Bval}, and the {\sc SSVal} problems are \#P-complete for unbalance games.
\end{proposition}

\begin{proof}
    Membership in \#P follows from the definition. In~\cite{MRS2024} is shown that counting the number of winning coalitions, the {\sc Bval}, and the {\sc SSVal} problems are \#P-complete for social disruption games on signed graphs with exactly one negative edge. Recall from Section~\ref{sec:SGs} that the number of winning coalitions can be computed from the number of losing coalitions. Since in this case the unbalance game $\cU(G)$ coincides with the social disruption game $\cD(G)$, the claim follows.
\end{proof}

\section{Negative triangle games}
\label{sec:NTGs}

In this section we study parameters and properties of negative triangle games, showing that several related computational problems are easier than in unbalance games.

From the definition and using similar arguments to those for unbalance games, we have the following results.

\begin{theorem}
\label{th:passers-tri}
Let $G=(V,E^+,E^-)$ be a signed graph containing at least one negative triangle, and let $\cNT(G)=(N,\cW)$.
    \begin{enumerate}
        \item There are neither passers nor dictators in $\cNT(G)$.
        \item $S\in\cWm$ in $\cNT(G)$ if and only if $G[S]$ is a negative triangle. 
        \item $\text{length}(\cNT(G))=3$ and $\text{swidth}(\cNT(G))=|V|-2$.
    \end{enumerate}
\end{theorem}

\begin{theorem}
    The {\sc Width} and {\sc Slength} problems are NP-hard for negative triangle games.
\end{theorem}

\begin{proof}
Finding a maximal losing coalition of maximum size is equivalent to finding the largest induced subgraph without negative triangles. When all edges in the graph are negative, this property translates in finding the largest induced subgraph without triangles. 
This problem is equivalent to the $C_3$-cycle transversal problem, asking for the smallest set of vertices whose removal leaves the graph without triangles. As the $C_3$-cycle transversal problem is known to be NP-hard~\cite{Yanna1978} even for graphs with maximum degree 4~\cite{Gros2011}, the result follows.
\end{proof}

Using arguments analogous to those in the proof of Theorem~\ref{thm:VetCrit}, but checking triangle structures, we obtain the following result.

\begin{theorem}
\label{th:nTG-Vet-Cri-Pro-Cor}
    The {\sc IsVetoer}, {\sc IsCritical}, {\sc IsProper} and {\sc Core} problems are poly\-nomial-time solvable for negative triangle games.
\end{theorem}

Next, we present further results concerning players.

\begin{theorem}
\label{th:nTG-Dum-Sym}
    The \textsc{IsDummy} and \textsc{AreSymmetric} problems are polynomial-time solvable for negative triangle games.
\end{theorem}

\begin{proof}
Let $G=(V,E^+,E^-)$ be a signed graph with $n$ vertices and let $\cNT(G)= (N,\cW)$. 

Recall that a player $u$ is a dummy iff it does not belong to any minimal winning coalition. Since $\cW^m$ consists of the negative triangles of $G$, $u$ is not a dummy precisely when it is contained in some negative triangle. This can be decided by checking whether any of the $\binom{n-1}{2}=(n-1)(n-2)/2$ triples containing $u$ induces a negative triangle. Therefore, \textsc{IsDummy} is polynomial time solvable.

For $u,v\in V$ with $u\neq v$, let $\Delta_G(u,v) = \{(w,w')\in E\mid \{u,v\} \cap \{w,w'\} =\emptyset \text{ and } uww'u \text{ is a negative triangle}\}$. Note that $\Delta_G(u,v)$ is the set of edges forming negative triangles with $u$ but without $v$.
We claim that vertices $u$ and $v$ are symmetric players in $\cNT(G)$ iff $\Delta_G(u,v)= \Delta_G(v,u)$. 

Assume that $\Delta_G(u,v)=\Delta_G(v,u)$. Let $S\subseteq V$ and $u,v\notin S$. If $S\in\cW$, by monotony, both $S\cup\{u\}$ and $S\cup\{v\}$ win. If $S\notin\cW$, then $S\cup\{u\}$ wins iff there exist $w,w'\in S$ such that $(w,w')\in\Delta_G(u,v)$, i.e., iff $(w,w')\in\Delta_G(v,u)$ iff $S\cup\{v\}$ wins. Therefore, $u$ and $v$ are symmetric.

If $\Delta_G(u,v)\neq \Delta_G(v,u)$, there is an edge that appears in one of the sets but not in the other; w.l.o.g., assume that $(w,w')\in \Delta_G(u,v)$ but $(w,w')\notin \Delta_G(v,u)$. Taking $S=\{w,w'\}$, we have that $S\cup\{u\}\in\cW$ but $S\cup\{v\}\notin\cW$. We conclude that $u$ and $v$ are not symmetric. 

As the sets $\Delta_G(u,v)$ and $\Delta_G(v,u)$ can be obtained in polynomial time, \textsc{AreSymmetric} is polynomial time solvable.
\end{proof}

\begin{theorem}
\label{th:nTG-Str}
    The \textsc{IsStrong} problem is coNP-complete for negative triangle games.
\end{theorem}
\begin{proof}
The problem belongs trivially to NP.
We show that the problem is NP-hard even when all the edges are negative. 

Let $G=(V,E^+,E^-)$ be a signed graph with $E^+=\emptyset$. Hence, every triangle is a negative triangle. Also, a negative triangle game $\cNT(G)$ is not strong iff $V$ can be partitioned into two sets $V_1$ and $V_2$ so that both $G[V_1]$ and $G[V_2]$ are triangle free, i.e., $V_1,V_2\notin\cW$. This subproblem can be seen as a variant of other partitioning problems appearing in the literature~\cite{AbuKhzam2015,Dross2017}.
To the best of our knowledge, the complexity of partitioning a graph into triangle free subgraphs remains unknown. Let us prove that the problem is NP-hard, which in turn will provide the coNP-completeness for \textsc{IsStrong}.

We provide a reduction from the \textsc{SetSplitting} problem: Given a collection $C$ of subsets of a finite set $S$, decide whether $S$ can be partitioned into $S_1$ and $S_2$ so that no subset in $C$ is entirely contained in either $S_1$ or $S_2$.
\textsc{SetSplitting} is NP-complete~\cite{GJ79}, even when every set in the collection has exactly three elements~\cite{Lov73}.

Let $C$ be a collection of 3-element subsets of $S$. We construct a graph $G(C)$ whose vertex set consists of $S$ and, for each $C_j\in C$, four additional vertices $\{x_{j,0},$ $x_{j,1},$ $x_{j,2},$ $x_{j,3}\}$. For each $C_j=\{a,b,c\}$, we add the edges of the gadget shown in Figure~\ref{fig:gadgets}. In Figure~\ref{fig:gadgets-ex}, we provide an example of the graph associated to an instance of the set splitting problem.  

\begin{figure}[t]
\begin{center}
		\begin{tikzpicture}[scale=1.5,thick]
		\tikzstyle{every node}=[minimum width=0pt, inner sep=2pt, circle]
			\draw (-1,1.5) node[draw, fill = lightgray] (0) { \scriptsize $x_{j,0}$};
			\draw ( 0,0.0) node[draw, fill = lightgray] (1) { \scriptsize $x_{j,1}$};
			\draw ( 1,1.5) node[draw] (2) { \scriptsize $x_{j,2}$};
			\draw ( 0,1.0) node[draw] (3) { \scriptsize $x_{j,3}$};
			\draw (-1,0.5) node[draw] (4) { \small $a$};
			\draw ( 0,2.0) node[draw, fill = lightgray] (5) { \small $b$};
			\draw ( 1,0.5) node[draw, fill = lightgray] (6) { \small $c$};
			\draw  (0) edge (1);
			\draw  (0) edge (2);
			\draw  (1) edge (2);
			\draw  (1) edge (4);
			\draw  (0) edge (4);
			\draw  (2) edge (6);
			\draw  (1) edge (6);
			\draw  (0) edge (5);
			\draw  (2) edge (5);
			\draw  (3) edge (5);
			\draw  (3) edge (6);
			\draw  (2) edge (3);
			\draw  (1) edge (3);
			\draw  (3) edge (4);
			\draw  (0) edge (3);
		\end{tikzpicture} \hspace{2cm}
	\end{center}
\caption{The gadget graph associated to a set $C_j=\{a,b,c\}$ together with a partition into triangle free induced subgraphs. See Theorem~\ref{th:nTG-Str}.}
\label{fig:gadgets}
\end{figure}
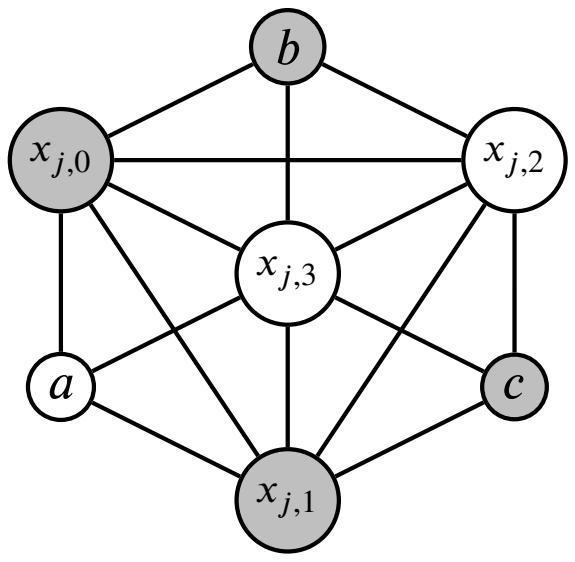

\begin{figure}
\begin{center}
		\begin{tikzpicture}[scale=2,thick]
		\tikzstyle{every node}=[minimum width=0pt, inner sep=2pt, circle]
			\draw (-1.5, 1.0) node[draw] (0) {$1$};
			\draw ( 0.0, 0.5) node[draw] (1) {$2$};
			\draw ( 0.0,-0.7) node[draw] (2) {$3$};
			\draw ( 1.5, 1.0) node[draw] (3) {$4$};
			\draw (-0.7, 0.8) node[draw]  (4) {};
			\draw ( 0.7, 0.8) node[draw]  (5) {};
			\draw ( 0.0, 1.8) node[draw]  (6) {};
			\draw ( 0.0, 1.2) node[draw]  (7) {};
			\draw (-0.9, 0.3) node[draw]  (8) {};
			\draw (-1.3,-0.5) node[draw]  (9) {};
			\draw (-0.4,-0.2) node[draw] (10) {};
			\draw (-0.9,-0.2) node[draw] (11) {};
			\draw ( 0.4,-0.2) node[draw] (12) {};
			\draw ( 1.3,-0.5) node[draw] (13) {};
			\draw ( 0.9, 0.3) node[draw] (14) {};
			\draw ( 0.9,-0.2) node[draw] (15) {};
			\draw  (0) edge (4);
			\draw  (1) edge (4);
			\draw  (1) edge (5);
			\draw  (3) edge (5);
			\draw  (3) edge (6);
			\draw  (0) edge (6);
			\draw  (1) edge (7);
			\draw  (4) edge (7);
			\draw  (6) edge (7);
			\draw  (5) edge (7);
			\draw  (3) edge (7);
			\draw  (0) edge (7);
			\draw  (2) edge (10);
			\draw  (1) edge (10);
			\draw  (1) edge (8);
			\draw  (0) edge (8);
			\draw  (0) edge (9);
			\draw  (2) edge (9);
			\draw  (1) edge (11);
			\draw  (10) edge (11);
			\draw  (2) edge (11);
            \draw  (11) edge (8);
			\draw  (9) edge (11);
			\draw  (0) edge (11);
			\draw  (1) edge (12);
			\draw  (2) edge (12);
			\draw  (2) edge (13);
			\draw  (3) edge (13);
			\draw  (3) edge (14);
			\draw  (3) edge (15);
			\draw  (14) edge (15);
			\draw  (13) edge (15);
			\draw  (12) edge (15);
			\draw  (2) edge (15);
			\draw  (8) edge (10);
			\draw  (8) edge (9);
			\draw  (9) edge (10);
			\draw  (13) edge (14);
			\draw  (12) edge (13);
			\draw  (1) edge (14);
			\draw  (12) edge (14);
			\draw  (4) edge (5);
			\draw  (4) edge (6);
			\draw  (5) edge (6);
            \draw  (1) edge (15);
		\end{tikzpicture}
	\end{center}
    \caption{The graph associated to the instance $\{1,2,3\},\{1,2,4\}$, $\{2,3,4\}$ of Set Splitting.}
    \label{fig:gadgets-ex}
\end{figure}
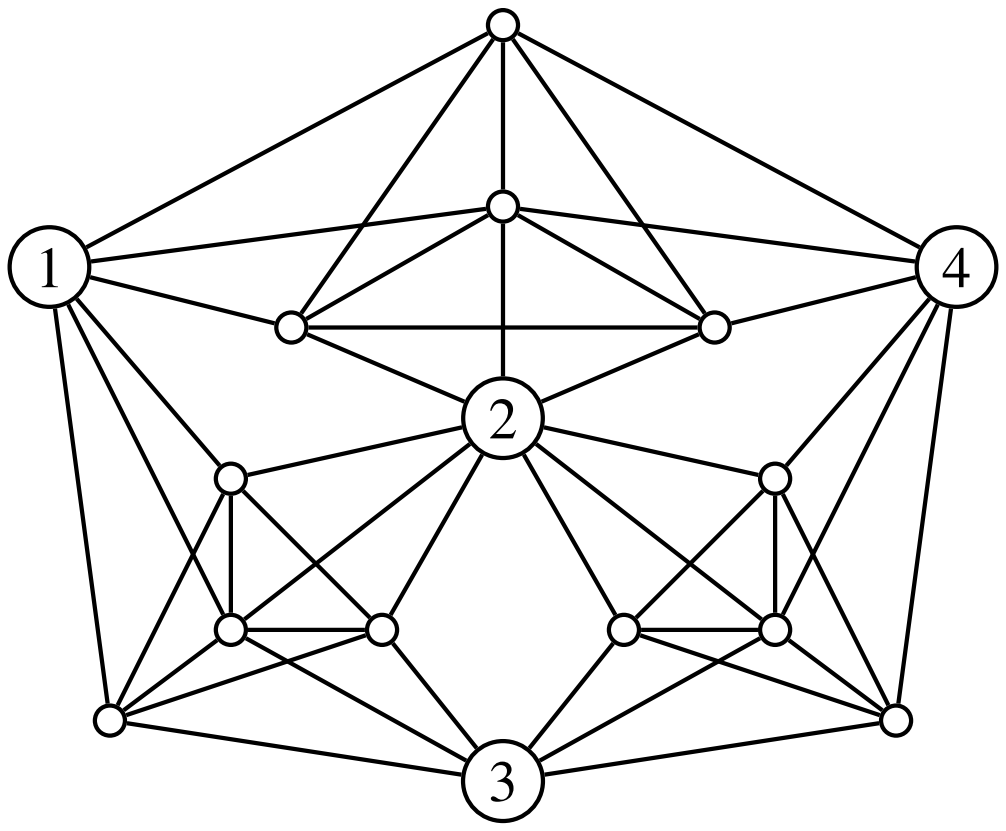

Observe that, by construction, in $G(C)$ there are no edges connecting directly the vertices in a set in $C$, therefore, the possible incidences among sets in $S$ can not create a triangle among vertices in $S$ in $G(C)$. In other words, a triangle in $G(C)$ is a triangle in one of the set gadgets.

Assume there is a partition $S_1,S_2$ \textit{splitting} $C$, i.e., for each set $C_j=\{a,b,c\}\in C$, two vertices lie in one part and the third in the other. W.l.o.g, assume $a$ is separated from $b$ and $c$. We can extend this partition to the gadget vertices as $\{a,x_{j,3},x_{j,2}\}$ and $\{b,c,x_{j,0},x_{j,1}\}$, as shown in Figure~\ref{fig:gadgets}. It is straightforward to verify that this extension yields a partition into two triangle free subgraphs.

Assume there is no partition $S_1$, $S_2$ splitting $C$. In this case, in any partition of $S$, some $C_j=\{a,b,c\}\in C$ is entirely contained in one part. 
Suppose $C_j=\{a,b,c\}\subseteq S_1$. To avoid triangles, one vertex of the triangle $x_{j,0}x_{j,1}x_{j,2}x_{j,0}$ must be placed in $S_1$; w.l.o.g., $x_{j,2}$. But then the triangle $x_{j,0}x_{j,1}x_{j,3}x_{j,0}$ remains, so one of its vertices must also be added to $S_1$. But any of them forms a triangle with the vertices already in $S_1$. Thus no extension yields two triangle free parts, and $G(C)$ admits no partition into two triangle free subgraphs.
As the graph $G(C)$ can be obtained in polynomial time, the claim follows.
\end{proof}

Analogously to Section~\ref{sec:UGs}, we finish with some results regarding counting problems.

\begin{theorem}
\label{th:hard-sg}
The {\sc Bval} problem and counting the number of winning (losing) coalitions are \#P-complete for negative triangle games.
\end{theorem}

\begin{proof}
    Membership in \#P follows from the definitions. For the hardness proof, we provide a reduction from the problem of counting independent sets in a graph, which is \#P-complete even for bipartite graphs~\cite{ProvanSBO1983}.

    Given a graph $G=(V,E)$, construct the signed graph $G'=(V',E'^+,E'^-)$ as follows: $V'=V\cup \{x,y,z\}$, where $x,y,z\notin V$, $E'^+=\{(x,y),(x,z)\}\cup \{(y,u)\mid u\in V\}$ and $E'^-=\{(y,z)\}\cup E$.
    Observe that, in $G'$, $x$ can form a negative triangle only with $\{y,z\}$. Hence, $x$ is critical to a coalition $C$ in $\nT(G')$ iff $\{x,y,z\}\subseteq C$ (so $G[C]$ contains a negative triangle) and $G[C\setminus\{x\}]$ is negative triangle free.
    The latter holds only if $C \cap V$ is an independent set; otherwise, $G[C\cap V]$ would contain a negative triangle.

    Note that $\textsc{Bval}(x)$ in $\nT(G')$ equals the number of independent sets in $G$, denoted $|I_S(G)|$. Since $G'$ can be constructed from $G$ in polynomial time, {\sc Bval} is \#P-hard.

    Consider the signed graph $G^-=(V,\emptyset,E)$, i.e., $G$ with all edges negative, and the games $\Gamma=\nT(G^-)$ and $\Gamma'=\nT(G')$.
    Let $C\in\cW(\Gamma')$, consider the following cases:

    \begin{itemize}
        \item If $y\notin C$, then $C\cap V\in\cW(\Gamma)$ as after removing $y$ the edge $(x,z)$ remains isolated. Any coalition in $\cW(\Gamma)$ can be extended in three ways by adding $\{x\}$, $\{z\}$, or $\{x,z\}$. Then, the number of such winning coalitions in $\Gamma'$ is $4|\cW(\Gamma)|$.
        \item If $y\in C$, we have two cases. (1) $\{x,z\}\not\subseteq C$. In this case, if $C\cap V \in I_S(G)$ no negative cycle will be formed as we need at least one negative edge in $G$. Any non independent set of $G$ can be extended in two ways by adding $\{x\}$ or $\{z\}$.
        Then, the number of such winning coalitions in $\Gamma'$ is $3 (2^n -|I_S(G)|)$, where $n=|V|$, as usual. (2) $\{x,z\}\subset C$. As $xyzx$ in $G'$ is a negative triangle, there is no restriction on $C\cap V$. Then, there are $2^n$ such winning coalitions.
    \end{itemize}
    We conclude that $|\cW(\Gamma')| = 4|\cW(\Gamma)| + 3 (2^n -|I_S(G)|) + 2^n$.
    If there is a polynomial-time algorithm to compute the number of winning coalitions in a negative triangle game, we could determine $|\cW(\Gamma)|$ and $|\cW(\Gamma')|$ in polynomial time. Consequently, by using the previous expression, $|I_S(G)|$ would also be computable in polynomial time. Therefore, the above counting problem is \#P-hard.
    \end{proof}

\section{Disruption triangle games}
\label{sec:DTGs}

We finish our results sections by studying parameters and properties of disruption triangle games. As with negative triangle games, several problems are computationally easier than in social disruption games. From the definition and arguments analogous to those for social disruption games, we obtain the following.

\begin{theorem}
\label{th:passers2}
Let $G=(V,E^+,E^-)$ be a signed graph containing at least one disruptor triangle, and let $\cDT(G)= (N,\cW)$.
    \begin{enumerate}
        \item There are neither passers nor dictators in $\cDT(G)$.
        \item $S\in\cWm$ in $\cDT(G)$ if and only if $G[S]$ is a disruptor triangle.
        \item $\text{length}(\cDT(G))=3$ and $\text{swidth}(\cDT(G))=|V|-2$.
    \end{enumerate}
\end{theorem}

\begin{theorem}
\label{th:Width-dTG}
    The {\sc Width} and {\sc Slength} problems are NP-hard for disruption triangle games.
\end{theorem}

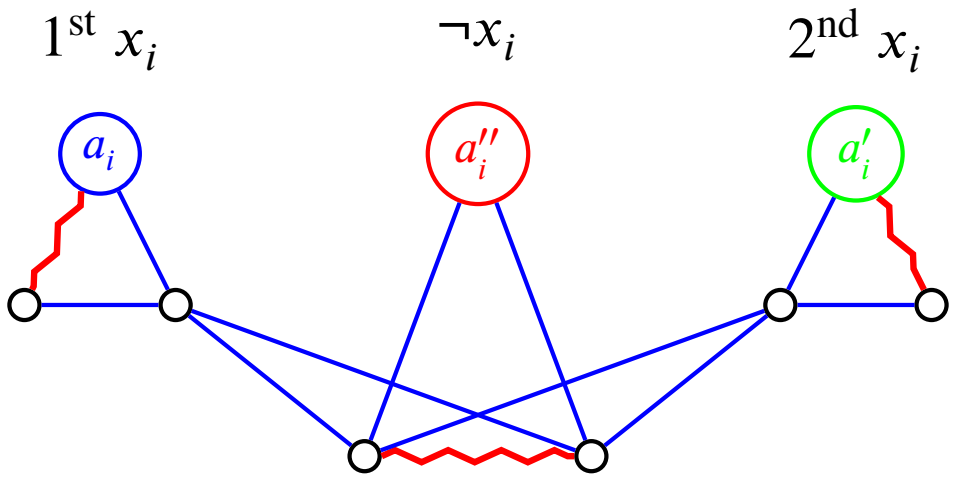
\begin{figure}
    \begin{center}
		\begin{tikzpicture}[scale=2.5,thick]
		\tikzstyle{every node}=[minimum width=0pt, inner sep=2pt, circle]
            \draw (-1.0,1.1) node[] {$1^{\text{st}}$ $x_i$};
			\draw (-1.0,0.8) node[draw,blue] (0) { \footnotesize $a_i$};
            \draw ( 0.0,1.1) node[] {$\neg x_i$};
            \draw ( 0.0,0.8) node[draw,red] (4) { \footnotesize $a_i''$};
			\draw ( 1.0,1.1) node[] {$2^{\text{nd}}$ $x_i$};
            \draw ( 1.0,0.8) node[draw,green] (2) { \footnotesize $a_i'$};
			\draw (-1.2,0.4) node[draw] (1) {};
			\draw (-0.8,0.4) node[draw] (5) {};
			\draw ( 0.8,0.4) node[draw] (6) {};
			\draw ( 1.2,0.4) node[draw] (3) {};
			\draw (-0.3,0.0) node[draw] (7) {};
			\draw ( 0.3,0.0) node[draw] (8) {};
			\draw[blue] (0) edge (5);
			\draw[blue] (1) edge (5);
			\draw[red, very thick, decorate, decoration={zigzag,amplitude=.4mm}]  (0)--(1);
			\draw[blue] (2) edge (6);
            \draw[blue] (3) edge (6);
			\draw[red, very thick, decorate, decoration={zigzag,amplitude=.4mm}]  (2) -- (3);
			\draw[red, very thick, decorate, decoration={zigzag,amplitude=.4mm}]  (7) -- (8);
			\draw[blue] (4) edge (8);
			\draw[blue] (4) edge (7);
            \draw[blue] (6) edge (8);
			\draw[blue] (6) edge (7);
			\draw[blue] (5) edge (7);
			\draw[blue] (5) edge (8);
		\end{tikzpicture}
	\end{center}
    \caption{The signed subgraph $G_i$ for variable $x_i$ used in Theorem~\ref{th:Width-dTG}.\label{fig:DTWth}}
\end{figure}

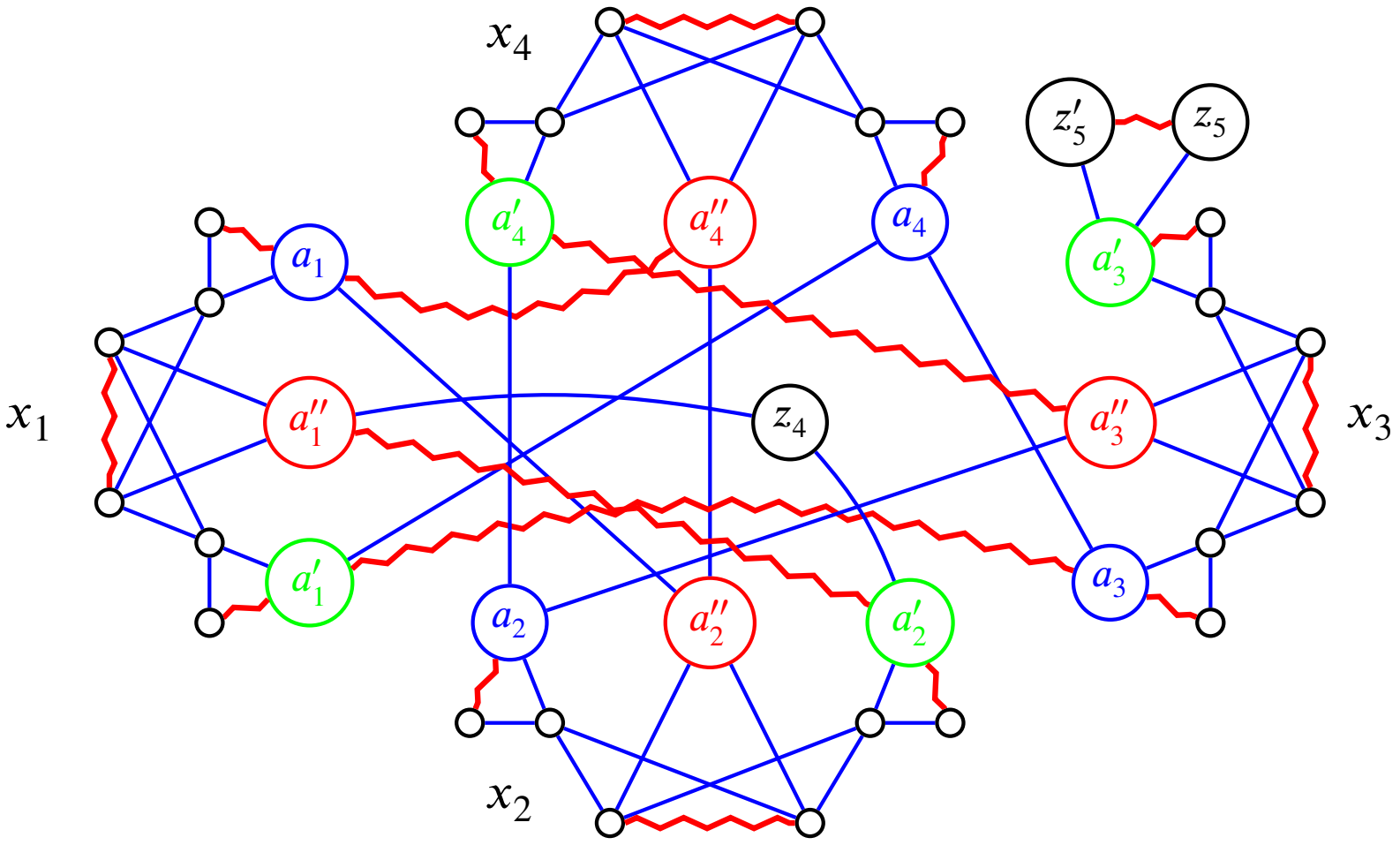
\begin{figure}
\begin{center}
		\begin{tikzpicture}[scale=1.5,thick]
		\tikzstyle{every node}=[minimum width=0pt, inner sep=2pt, circle]
			\draw (-2.0, 0.8) node[draw,blue] (0) {\footnotesize $a_1$};
			\draw (-2.0, 0.0) node[draw,red] (4) { \footnotesize $a_1''$};
			\draw (-2.0,-0.8) node[draw,green] (2) { \footnotesize $a_1'$};
			\draw (-3.4,-0.0) node {$x_1$};
			\draw (-2.5, 1.0) node[draw] (1) {};
			\draw (-2.5, 0.6) node[draw] (5) {};
			\draw (-2.5,-0.6) node[draw] (6) {};
			\draw (-2.5,-1.0) node[draw] (3) {};
			\draw (-3.0, 0.4) node[draw] (7) {};
            \draw (-3.0,-0.4) node[draw] (8) {};
			\draw (-1.0,-1.9) node {$x_2$};
			\draw (-1.0,-1.0) node[draw,blue] (9) { \footnotesize $a_2$};
			\draw ( 0.0,-1.0) node[draw,red] (11) { \footnotesize $a_2''$};
            \draw ( 1.0,-1.0) node[draw,green] (10) { \footnotesize $a_2'$};
            \draw (-1.2,-1.5) node[draw] (18) {};
			\draw (-0.8,-1.5) node[draw] (21) {};
			\draw ( 0.8,-1.5) node[draw] (20) {};
			\draw ( 1.2,-1.5) node[draw] (19) {};
			\draw (-0.5,-2.0) node[draw] (22) {};
			\draw ( 0.5,-2.0) node[draw] (23) {};
			\draw ( 3.3, 0.0) node {$x_3$};
            \draw ( 2.0, 0.8) node[draw,green] (13) { \footnotesize $a_3'$};
			\draw ( 2.0, 0.0) node[draw,red] (14) { \footnotesize $a_3''$};
			\draw ( 2.0,-0.8) node[draw,blue] (12) { \footnotesize $a_3$};
			\draw ( 2.5, 1.0) node[draw] (30) {};
			\draw ( 2.5, 0.6) node[draw] (33) {};
			\draw ( 2.5,-0.6) node[draw] (32) {};
			\draw ( 2.5,-1.0) node[draw] (31) {};
			\draw ( 3.0, 0.4) node[draw] (35) {};
			\draw ( 3.0,-0.4) node[draw] (34) {};
            \draw (-1.0, 1.9) node {$x_4$};
			\draw (-1.0, 1.0) node[draw,green] (16) { \footnotesize $a_4'$};
			\draw ( 0.0, 1.0) node[draw,red] (15) { \footnotesize $a_4''$};
			\draw ( 1.0, 1.0) node[draw,blue] (17) { \footnotesize $a_4$};
            \draw (-1.2, 1.5) node[draw] (24) {};
			\draw (-0.8, 1.5) node[draw] (26) {};
			\draw (-0.5, 2.0) node[draw] (28) {};
			\draw ( 0.5, 2.0) node[draw] (29) {};
            \draw ( 0.8, 1.5) node[draw] (27) {};
			\draw ( 1.2, 1.5) node[draw] (25) {};
			\draw ( 2.5,1.5) node[draw] (37) { {\footnotesize $z_{5}$}};
			\draw ( 1.8,1.5) node[draw] (38) { {\footnotesize $z_5'$}};
			\draw ( 0.4, 0.0) node[draw] (36) { {\footnotesize $z_4$}};
			\draw[blue]  (0) edge (5);
			\draw[blue]  (1) edge (5);
			\draw[red, very thick, decorate, decoration={zigzag,amplitude=.4mm}]  (0) -- (1);
			\draw[blue]   (2) edge (6);
			\draw[blue]   (3) edge (6);
			\draw[red, very thick, decorate, decoration={zigzag,amplitude=.4mm}]  (2) -- (3);
			\draw[red, very thick, decorate, decoration={zigzag,amplitude=.4mm}]  (7) -- (8);
			\draw[blue]  (4) edge (8);
			\draw[blue]  (4) edge (7);
			\draw[blue]  (6) edge (8);
			\draw[blue]  (6) edge (7);
			\draw[blue]  (5) edge (7);
			\draw[blue]  (5) edge (8);
			\draw[red, very thick, decorate, decoration={zigzag,amplitude=.4mm}]  (9) -- (18);
			\draw[red, very thick, decorate, decoration={zigzag,amplitude=.4mm}]  (10) -- (19);
			\draw[blue]  (10) edge (20);
			\draw[blue]  (19) edge (20);
			\draw[blue]  (9) edge (21);
			\draw[blue]  (18) edge (21);
			\draw[blue]  (21) edge (22);
			\draw[blue]  (21) edge (23);
			\draw[blue]  (20) edge (22);
			\draw[blue]  (20) edge (23);
			\draw[blue]  (11) edge (22);
			\draw[blue]  (11) edge (23);
			\draw[red, very thick, decorate, decoration={zigzag,amplitude=.4mm}]  (22) -- (23);
			\draw[red, very thick, decorate, decoration={zigzag,amplitude=.4mm}]  (12) -- (31);
			\draw[blue]  (12) edge (32);
			\draw[blue]  (31) edge (32);
			\draw[blue]  (32) edge (35);
			\draw[blue]  (32) edge (34);
			\draw[red, very thick, decorate, decoration={zigzag,amplitude=.4mm}]  (34) -- (35);
			\draw[blue]   (13) edge (33);
			\draw[red, very thick, decorate, decoration={zigzag,amplitude=.4mm}]  (13) -- (30);
			\draw[blue]  (30) edge (33);
			\draw[blue]  (33) edge (35);
			\draw[blue]  (33) edge (34);
			\draw[blue]  (14) edge (35);
			\draw[blue]  (14) edge (34);
			\draw[red, very thick, decorate, decoration={zigzag,amplitude=.4mm}]  (17) -- (25);
			\draw[blue]  (25) edge (27);
			\draw[blue]  (17) edge (27);
			\draw[red, very thick, decorate, decoration={zigzag,amplitude=.4mm}]  (16) -- (24);
			\draw[blue]  (16) edge (26);
			\draw[blue]  (24) edge (26);
			\draw[blue]  (27) edge (29);
			\draw[blue]  (27) edge (28);
			\draw[red, very thick, decorate, decoration={zigzag,amplitude=.4mm}]  (28) -- (29);
			\draw[blue]  (15) edge (28);
			\draw[blue]  (15) edge (29);
			\draw[blue]  (26) edge (28);
			\draw[blue]  (26) edge (29);
			\draw[blue]  (0) edge (11);
			\draw[blue]  (11) edge (15);
            \draw[red, very thick, decorate, decoration={zigzag,amplitude=.4mm}]  (0) to[bend right=30] (15);
			\draw[red, very thick, decorate, decoration={zigzag,amplitude=.4mm}]  (2) to[bend left=18] (12);
			\draw[blue]  (12) edge (17);
			\draw[blue]  (2) edge (17);
			\draw[blue]  (9) edge (14);
			\draw[red, very thick, decorate, decoration={zigzag,amplitude=.4mm}]  (14) --(16);
			\draw[blue]  (9) edge (16);
			\draw[blue]  (4) to[bend left=10] (36);
			\draw[blue]  (10) to[bend right=10] (36);
			\draw[red, very thick, decorate, decoration={zigzag,amplitude=.4mm}]  (4) to[bend left=5] (10);
			\draw[blue]  (13) edge (38);
			\draw[red, very thick, decorate, decoration={zigzag,amplitude=.4mm}]  (37) -- (38);
			\draw[blue]  (13) edge (37);
		\end{tikzpicture}
	\end{center}
\caption{Example of the construction of the signed graph $G$ for the formula $(\tblue{x_1} \lor \tred{\neg x_2} \lor \tred{\neg x_4})\land (\tgreen{x_1}\lor\tblue{x_3} \lor \tblue{x_4}) \land ( \tblue{x_2} \lor \tred{\neg x_3} \lor \tgreen{x_4}) \land (\tred{\neg x_1} \lor \tgreen{x_2}) \land ( \tgreen{x_3})$.\label{fig:DTWth-ex}}
\end{figure}

\begin{proof}
Our proof adapts the NP-hardness proof for $C_3$-cycle transversal of~\cite{Gros2011}. We reduce from 3-SAT$_3$, a variant of 3-SAT where the input is a boolean formula in CNF such that each clause has at most three literals and each variable appears exactly three times (twice positively and once negatively). The 3-SAT$_3$ problem is NP-complete~\cite{GJ79}. 

Given an instance $F$ of the 3-SAT$_3$ problem with $n$ variables $x_1,x_2,\dots,x_n$ and $m$ clauses $C_1,C_2,\dots, C_m$, we construct a signed graph $G$ as follows:

\begin{itemize}
    \item For each variable $x_i$, we include the signed subgraph $G_i$ shown in Figure~\ref{fig:DTWth}. Vertices $a_i$, $a'_i$, and $a''_i$ correspond to the first and second occurrences of $x_i$, and the occurrence of $\neg x_i$, respectively, establishing a one-to-one correspondence with the three occurrences of $x_i$ in $F$.
    \item Each clause $C_j$ is replaced by a disruptor triangle as follows:
    \begin{itemize}
        \item If $|C_j|=3$, the disruptor triangle connects the vertices corresponding to its literals. 
         \item If $|C_j|=2$, add a new vertex $z_j$ and form the disruptor triangle with the two literal vertices and $z_j$.
         \item If $|C_j|=1$, add two new vertices $z_j,z_j'$ and form the disruptor triangle with the literal vertex and $z_j,z_j'$.
    \end{itemize}
\end{itemize}
An example of the construction is shown in Figure~\ref{fig:DTWth-ex}. The unsigned graph $G'$, obtained by making all edges of $G$ positive, coincides with the construction of~\cite[Fig.~8, Th.~11]{Gros2011} used to prove that the $C_3$-cycle transversal problem is NP-hard. In particular, they prove that $F$ is satisfiable iff $G'$ has a minimum triangle transversal of size $3n$.

Since triangles in $G'$ correspond one-to-one to disruptor triangles in $G$, it follows that $F$ is satisfiable iff $\text{Width}(\cDT(G))=3n$.
\end{proof}

By using the same argument as for Theorem~\ref{th:nTG-Vet-Cri-Pro-Cor}, and replacing negative triangles by disruptor triangles in the proof of Theorem~\ref{th:nTG-Dum-Sym}, we have the following results.

\begin{theorem}
    The {\sc IsVetoer}, {\sc IsCritical}, {\sc IsProper} and {\sc Core} problems are polynomial time solvable for disruption triangle games.
\end{theorem}

\begin{theorem}
The \textsc{IsDummy} and \textsc{AreSymmetric} problems are polynomial-time solvable for disruption triangle games.
\end{theorem}

Now, in the same line as proof of Theorem~\ref{th:nTG-Str}, we stablish the following outcome.

\begin{theorem}
The \textsc{IsStrong} problem is coNP-complete for disruption triangle games. 
\end{theorem}

\begin{proof}
The problem is trivially in coNP. We establish NP-hardness via a reduction from \textsc{SetSplitting} on 3-element subsets (see again~\cite{Lov73,GJ79}).

Let $C$ be a collection of 3-element subsets of $S$. We construct a graph $G(C)$ whose vertex set consists of $S$ and, for each $C_j=\{a,b,c\}\in C$, twelve additional vertices grouped into four sets of three vertices: $\{a_{j,1}, a_{j,2}, a_{j,3}\}$,$\{b_{j,1}, b_{j,2}, b_{j,3}\}$, $\{c_{j,1},c_{j,2}, c_{j,3}\}$ and 
$\{x_{j,a},x_{j,b}, x_{j,c}\}$. The signed edges are arranged according to the gadget in Figure~\ref{fig:gadgets-disT}.

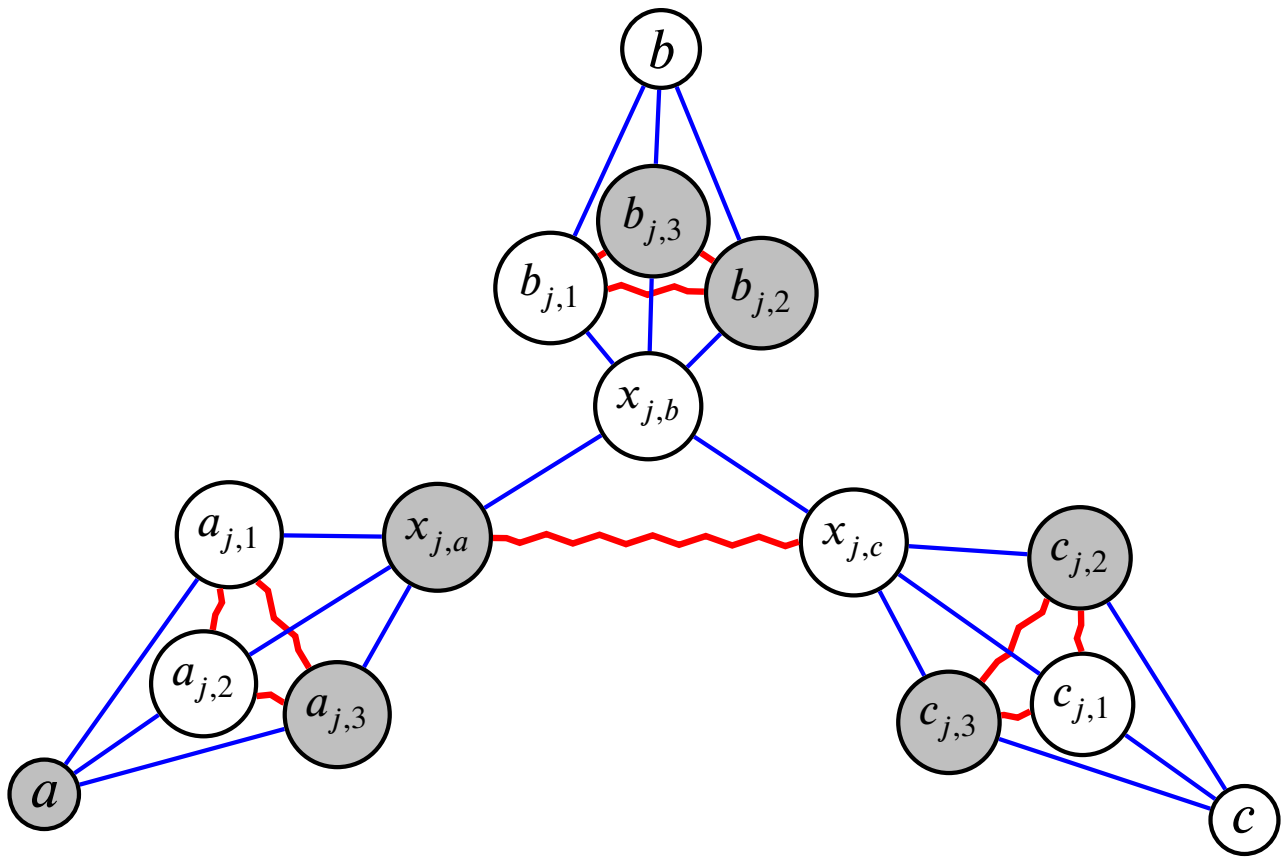
\begin{figure}[t]
\begin{center}
\begin{tikzpicture}[scale=1.7,thick]
		\tikzstyle{every node}=[minimum width=0pt, inner sep=2pt, circle]
			\draw (-3.56,-0.46) node[draw,fill=lightgray] (0) {$a$};
			\draw (-1.16,2.44) node[draw] (1) {$b$};
			\draw (1.11,-0.56) node[draw] (2) {$c$};
			\draw (-2.84,0.55) node[draw] (3) { \tiny \footnotesize{$a_{j,1}$}};
			\draw (-2.94,-0.03) node[draw] (4) { \tiny \footnotesize{$a_{j,2}$}};
			\draw (-2.42,-0.15) node[draw,fill=lightgray] (5) { \tiny \footnotesize{$a_{j,3}$}};
			\draw (-1.59,1.51) node[draw] (6) { \tiny \footnotesize{$b_{j,1}$}};
			\draw (-0.77,1.49) node[draw,fill=lightgray] (7) { \tiny \footnotesize{$b_{j,2}$}};
			\draw (-1.19,1.77) node[draw,fill=lightgray] (8) { \tiny \footnotesize{$b_{j,3}$}};
			\draw (0.48,-0.11) node[draw] (9) { \tiny \footnotesize{$c_{j,1}$}};
			\draw (0.47,0.46) node[draw,fill=lightgray](10) { \tiny \footnotesize{$c_{j,2}$}};
			\draw (-0.04,-0.18) node[draw,fill=lightgray] (11) { \tiny \footnotesize{$c_{j,3}$}};
			\draw (-1.21,1.05) node[draw] (12) { \tiny \footnotesize{$x_{j,b}$}};
			\draw (-0.41,0.52) node[draw] (13) { \tiny \footnotesize{$x_{j,c}$}};
			\draw (-2.03,0.54) node[draw,fill=lightgray](14) { \tiny \footnotesize{$x_{j,a}$}};
			\draw[blue] (1) edge (6);
			\draw[blue] (1) edge (8);
			\draw[blue] (1) edge (7);
            \draw[red, very thick, decorate, decoration={zigzag,amplitude=.3mm}] (6)--(8);
            \draw[red, very thick, decorate, decoration={zigzag,amplitude=.3mm}] (6)--(7);
            \draw[red, very thick, decorate, decoration={zigzag,amplitude=.3mm}] (7)--(8);
			\draw[blue] (6) edge (12);
			\draw[blue] (8) edge (12);
			\draw[blue] (7) edge (12);
			\draw[blue] (12) edge (14);
            \draw[red, very thick, decorate, decoration={zigzag,amplitude=.3mm}] (13)--(14);
			\draw[blue] (12) edge (13);
			\draw[red, very thick, decorate, decoration={zigzag,amplitude=.3mm}] (3)--(4);
            \draw[red, very thick, decorate, decoration={zigzag,amplitude=.3mm}] (4)--(5);
            \draw[red, very thick, decorate, decoration={zigzag,amplitude=.3mm}] (3)--(5);
			\draw[blue] (4) edge (14);
			\draw[blue] (5) edge (14);
			\draw[blue] (3) edge (14);
			\draw[blue] (0) edge (4);
			\draw[blue] (0) edge (5);
			\draw[blue] (0) edge (3);
            \draw[red, very thick, decorate, decoration={zigzag,amplitude=.3mm}] (10)--(11);
            \draw[red, very thick, decorate, decoration={zigzag,amplitude=.3mm}] (9)--(10);
            \draw[red, very thick, decorate, decoration={zigzag,amplitude=.3mm}] (9)--(11);
			\draw[blue] (11) edge (13);
			\draw[blue] (10) edge (13);
			\draw[blue] (9) edge (13);
			\draw[blue] (2) edge (9);
			\draw[blue] (2) edge (10);
			\draw[blue] (2) edge (11);
\end{tikzpicture}
\end{center}
\caption{The gadget signed graph associated to a set $C_j=\{a,b,c\}$ together with a partition into disruptor triangle free induced subgraphs having $a$ in one part, and $b,c$ in the other.}
\label{fig:gadgets-disT}
\end{figure}

Observe that, by construction, in $G(C)$ there are no edges connecting directly the vertices in a set in $C$, therefore, the possible incidences among sets in $S$ can not create a disruptor triangle among vertices in $S$ in $G(C)$. In other words, a disruptor triangle in $G(C)$ is a disruptor triangle in one of the set gadgets.

Assume there is a partition $S_1$, $S_2$ splitting $C$, i.e., for each set $C_j=\{a,b,c\}\in C$, two vertices lie in one part and the third in the other. W.l.o.g, assume that $a$ is separated from $b$ and $c$. We can extend this partition to the gadget vertices as shown in Figure~\ref{fig:gadgets-disT}. Note that this extension yields a partition into two disruptor triangle free subgraphs.

Assume there is no partition $S_1$, $S_2$ splitting $C$. In this case, in any partition of $S$, some $C_j=\{a,b,c\}\in C$ is entirely contained in one part. Suppose $C_j=\{a,b,c\}\subseteq S_1$. To avoid disruption triangles, two of the vertices in $\{a_{j,1}, a_{j,2}, a_{j,3}\}$ must belong to $S_2$, otherwise a disruptor triangle including $a$ will not be avoided. But then, $x_{j,a}$ must belong to $S_1$. The same argument applied to $b$ and $c$.
Thus, the three vertices $\{x_{j,a},x_{j,b},x_{j,c}\}$ must be added to $S_1$, but then $G[S_1]$ will contain a disruptor triangle. 
We conclude there is no partition of $G(C)$ into two disruptor triangle free subgraphs.

As the graph $G(C)$ can be obtained in polynomial time, the claim follows.
\end{proof}

Next, using arguments analogous to those in the proof of Theorem~\ref{th:hard-sg}, we obtain the following result.

\begin{theorem}
The {\sc Bval} problem and
counting the number of winning (losing) coalitions are \#P-complete for disruption triangle games.
\end{theorem}

\begin{proof}
    Given a graph $G=(V,E)$ with $n=|V|$, the {\sc Bval} problem is \#P-complete via the same reduction and using the same construction $G'$ from the proof of Theorem~\ref{th:hard-sg}.
    
    Consider the game $\Gamma=\cDT(G')$. Let $I_S(G)$ be the family of independent sets of $G$.
    Let $C\in\cW(\Gamma)$, then $y\in C$ as each disruptor triangle in $G'$ includes $y$. Therefore, we have just two cases:
    \begin{itemize}
        \item $\{x,z\}\subset C$. As $xyzx$ is a disruptor triangle, there are $2^n$ such winning coalitions.
        \item $\{x,z\}\not\subseteq C$. As $C\cap V\notin I_S(G)$, there are $3(2^n-|I_S(G)|)$ such winning coalitions.
    \end{itemize}
    We conclude that $|\cW(\Gamma)| = 2^n + 3(2^n-|I_S(G)|).$
    If there is a polynomial-time algorithm to compute the number of winning coalitions in a disruption triangle game, we could determine $|\cW(\Gamma)|$ and therefore $|I_S(G)|$ in polynomial time, so the claim follows.
\end{proof}

Computing $\textsc{Bval}$ and $\textsc{SSval}$ for unbalance games and social disruption games when the signed graph has exactly one negative edge is \#P-hard. Our next result shows that this is not the case for negative triangle and disruption triangle games.

\begin{theorem}
    Let $G=(V,E^+,\{(u,v)\})$ be a signed graph with only one negative edge. Consider the set $\Delta(u,v) = \{w\in V \mid uvwu \text{ is a triangle}\}$.
    \begin{enumerate}
        \item[(i)] Let $w\in V\setminus\{u,v\}$, $w\notin \Delta(u,v)$ iff $w$ is a dummy in $\cDT(G)$ and $\cNT(G)$.
        \item[(ii)] $u$ and $v$ are symmetric players in $\cDT(G)$ and $\cNT(G)$.
        \item[(iii)] If $w,w'\in \Delta(u,v)$, $w$ and $w'$ are symmetric players in $\cDT(G)$ and $\cNT(G)$.
        \item[(iv)] The $\textsc{Bval}$, $\textsc{SSval}$, and the problem of counting the number of winning coalitions are polynomial-time solvable for $\cDT(G)$ and $\cNT(G)$.
    \end{enumerate}
\end{theorem}

\begin{proof}
~
\begin{enumerate}
\item[(i)]
It follows from the definition of $\Delta(u,v)$.
Observe that $w \notin \Delta(u,v)$ indicates that $w$ does not belong to any negative or disruptor triangle.

\item[(ii)] 
Note that for a coalition $S\subseteq N\setminus\{u,v\}$, both $S\cup \{i\}$ and $S\cup \{j\}$ are losing coalitions and $S\cup\{u,v\}\in\cW$, so the claim follows.

\item[(iii)]
Let $w,w'\in \Delta(u,v)$ and $S\subseteq N\setminus\{w,w'\}$, $S\in \cL$. Therefore, $S\cup \{w\}\in \cW$ iff $u,v\in S$, but in this case also $S\cup \{w'\}\in \cW$, so the claim follows.

\item[(iv)]
Let $n=|V|$ and $\delta = |\Delta(u,v)|$. Note that, $S\in\cW$ iff $\{u,v\}\in S$ and $S\cap\Delta(u,v)\neq\emptyset$. Therefore, there are $\delta\cdot 2^{n-3}$ winning coalitions. For Banzhaf value, we have the following:

\begin{itemize}
\item $\textsc{Bval}(w)=0$, for $w\notin \Delta(u,v)\cup\{u,v\}$.
\item $\textsc{Bval}(w)= 2^{n-3-\delta}$, for $w\in \Delta(u,v)$.
\item $\textsc{Bval}(u)=\textsc{Bval}(v) = \delta\cdot2^{n-3}$.
\end{itemize}
We now turn to the Shapley–Shubik value:
\begin{itemize}
\item $\textsc{SSval}(w)=0$, for $w\notin \Delta(u,v)\cup\{u,v\}$.

\item 
Since $w\in\Delta(u,v)$ is pivot only to coalitions $S$ such that $u,v\in S$ and $S\cap \Delta(u,v)=\emptyset$,
$\textsc{SSval}(w) =
\sum\limits_{k=2}^{n-\delta}
\binom{n-\delta-2}{k-2}\,
\frac{k!\,
(n-(k+1))!}{n!}$, for $w\in \Delta(u,v)$.

\item

For $u$ to be pivotal in a coalition $S$, it is necessary that both $v$ and at least one element of $\Delta(u,v)$ belong to $S$. Thus,

$\textsc{SSval}(u) =
\sum\limits_{k_1=1}^\delta
\sum\limits_{k_2=0}^{n-\delta-2}
\binom{\delta}{k_1}
\binom{n-\delta-2}{k_2}
\frac{(k_1+k_2+1)!\,(n-(k_1+k_2+2))!}{n!}$,
where the first summation ranges over the number $k_1\ge1$ of elements of $\Delta(u,v)$ in the considered set, and the second summation ranges over the remaining number of  elements $k_2\ge0$ from $V \setminus (\Delta(u,v) \cup \{u,v\})$, leading to a set with $k=k_1+k_2+1$ elements.

A similar argument applies to $v$, giving
$\textsc{SSval}(v) = \textsc{SSval}(u)$.
\end{itemize}

As $\Delta(u,v)$ can be computed in polynomial time, the claim follows.
\end{enumerate}
\end{proof}

\section{Conclusions}
\label{sec:conclusions}

We have introduced and analyzed imbalance in social networks, we have introduced and analyzed several new classes of simple games, providing a framework to capture several levels of imbalance. In particular, we have defined the notions of unbalance games, negative triangle games, and disruption triangle games, in which winning coalitions are characterized by the presence of specific cycle structures associated with different levels of conflict besides the most studied of social stability and  structural balance. These models extend the concept of social disruption games~\cite{MRS2024} used to study structural balance in the absence of disruptor cycles. We have developed a complementary perspective by considering the corresponding disruption games in which a coalition wins when its removal destroys the network imbalance. This approach has led to the formulation of balance games, social stable games, negative triangle preventing games, and disruption triangle preventing games, thereby offering a unified view that captures both the emergence and the prevention of imbalance in signed networks. Interestingly enough the notions of emergence and prevention of imbalance lead to pairs of dual games.

We have analyzed parameters and properties of all these games from a computational complexity perspective; Table~\ref{tab:results-2} summarizes the results. The last four columns follow directly by duality from the first four. Some problems remain open, such as deciding decisiveness or computing the Shapley–Shubik value for negative triangle and disruption triangle games (and their duals). The main challenge is that techniques used for properness and strongness do not extend to decisiveness.
Notably, the {\sc IsDecisive} problem for simple games represented by its minimal winning coalitions (without restrictions)~\cite{MRS15b} can be solved in quasi-polynomial time~\cite{RP11}, whereas for certain graph-based games, such as influence games, it is NP-complete~\cite{MRS15}. It would be valuable to identify topological restrictions under which hard problems become polynomial-time solvable. Alternatively, approximation approaches could be explored, as in other graph-based simple games where NP-hard problems like {\sc Width} have been tackled using bio-inspired metaheuristics~\cite{Riquelme2022}.

On the other hand, signed graphs admit a switching operation on vertices, which flips the sign of all incident edges. This operation preserves the imbalance properties of the network~\cite{Zaslavsky1982} and, consequently, the structural properties of unbalance, social disruption, balance, and social stable games. In contrast, this invariance does not extend to negative triangle and disruption triangle games, nor to their duals. Understanding how these properties behave under switching in these cases remains an interesting direction for future research.

As further work, it would also be worthwhile to consider additional power indices and coefficients, such as the H\"oller and Deegan–Packel indices, among others~\cite{Fre11}, the signed clustering coefficient~\cite{Kunegis14}, or the frustration index~\cite{CapSte22}.
Note that, in simple games on signed graphs with triangle-based minimal winning coalitions, power indices and coefficients based on them are computable in polynomial time.

There are many imbalance measures proposed in the literature~\cite{HPK2025}. The power indices in the games introduced in this paper provide ways to assess players' relevance in generating or preventing imbalance. We plan to apply the simple games proposed in this paper and their corresponding power indices to draw conclusions in real networks like the ones used in~\cite{RDJD2024,GGS2024}.

\section*{Generative AI Statement}
Generative AI was not used to produce any demonstrations or results reported in this study.

\section*{Conflict of interest statement}
The authors have no competing interests to declare that are relevant to the content of this article. 

\section*{Acknowledgments}
F. Riquelme was supported by the Fondecyt Regular 1250207 from ANID, Chile.
This work has been partially supported by the Spanish Agencia Estatal de Investigaci\'{o}n AEI/10.13039/
501100011033 (Project PID2020-112581GB-C21 MOTION).

%
%
%
\bibliographystyle{elsarticle-num}
\bibliography{biblio}

\end{document}